\documentclass{aa}

\usepackage{graphicx}
\usepackage{amsmath}
\usepackage[varg]{txfonts}
\usepackage[colorlinks=true, allcolors=blue]{hyperref}

\def\etal{{et al.}}
\def\mbh{M_{\rm CO}}
\newcommand{\medd}{\dot{M}_\mathrm{Edd}}
\newcommand{\mdot}{{\dot{{M}}}}
\newcommand{\rin}{r_{\rm in}}
\newcommand{\rci}{r_{\rm ci}}
\newcommand{\rcm}{r_{\rm cm}}
\newcommand{\rco}{r_{\rm co}}
\newcommand{\vin}{\vt_{\rm in}}
\newcommand{\thetain}{\Theta_{\rm in}}
\newcommand{\ie}{i.e.,~}
\newcommand{\vtot}{v_{\rm tot}}
\def\rg{r_{\rm g}}
\def\rsh{r_{\rm sh}}
\def\msolar{M_{\odot}}
\newcommand{\qbr}{Q_{\rm br}}
\newcommand{\qsy}{Q_{\rm syn}}
\newcommand{\qcbr}{Q_{\rm bcomp}}
\newcommand{\qcsy}{Q_{\rm scomp}}
\newcommand{\ndelec}{n_{\rm e^-}}
\newcommand{\ndpos}{n_{\rm e^+}}
\newcommand{\tk}{\tilde{K}}
\newcommand{\ndpro}{n_{\rm p}}
\newcommand{\melec}{m_{\rm {e}}}
\newcommand{\elec}{{\rm {e^-}}}
\newcommand{\pos}{{\rm {e^+}}}
\newcommand{\pro}{{\rm {p}}}
\newcommand{\kb}{k_{\rm {b}}}
\newcommand{\mpro}{m_{\rm p}}
\newcommand{\trp}{t_{\rm r\phi}}
\newcommand{\as}{a_{\rm s}}
\newcommand{\dq}{\Delta Q}
\newcommand{\trpr}{t_{\rm r\phi,Real}}
\newcommand{\te}{T_{\rm e}}
\newcommand{\vt}{\vartheta}
\newcommand{\lbol}{L_{\rm bol}}
\newcommand{\jnubr}{j_{\nu, {\rm br}}}
\newcommand{\jnusyn}{j_{\nu, {\rm syn}}}
\newcommand{\fnuscomp}{F_{\nu, {\rm scomp}}}
\newcommand{\fnubcomp}{F_{\nu, {\rm bcomp}}}
\newcommand{\fnuunsc}{F_{\nu, {\rm unsc}}}
\newcommand{\lacc}{L_{\rm acc}}
\newcommand{\lwind}{L_{\rm wind}}
\newcommand{\etar}{\eta_{\rm R}}
\newcommand{\thetai}{\theta_i}
\newcommand{\etael}{\eta_{\rm El}}
\newcommand{\thetae}{\Theta_{\rm e}}
\defcitealias{s25}{S25}

\begin{document}

   \title{Spectral signatures of transonic accretion and wind flows around compact objects}
\titlerunning{Spectral signatures of transonic flows}
\authorrunning{Sarkar \etal}

   \author{Shilpa Sarkar\inst{\ref{instasu},\ref{instharish}} \corrauth{shilpa.sarkar30@gmail.com}
   \and Ji\v{r}\'{i} Kub\'{a}t\inst{\ref{instasu}} \email{jiri.kubat@asu.cas.cz}
   \and Brankica Kub\'{a}tov\'{a}\inst{\ref{instasu}} \email{brankica.kubatova@asu.cas.cz}
        }

\institute{Astronomical Institute, Academy of Sciences of the Czech Republic, Fri\v{c}ova 298, CZ-251 65 Ond\v{r}ejov, Czech Republic \label{instasu}
\and
Harish-Chandra Research Institute, Chhatnag Road, Prayagraj, 211019, Uttar Pradesh, India \label{instharish}
}

   \date{Received September 30, 2025}

 \abstract
{The flows around compact objects are inherently transonic
in nature. Describing such flows requires solving the
hydrodynamic equations governing the system, namely the
continuity equation, the radial and azimuthal momentum
balance equations, and the first law of thermodynamics.
These equations admit two complementary classes of
solutions: accretion flows directed toward the
compact object and thermally driven outflows or winds.
The structure and dynamics of both solutions are strongly
influenced by viscosity, radiative cooling, and relativistic
thermodynamics, and hence it is not trivial to obtain
them. In particular, it has been shown that realistic
viscosity prescriptions, in which the viscous stress is
proportional to the differential angular velocity, introduce
significant mathematical difficulties that hinder the direct
computation of global transonic solutions. Although recent
studies have developed successful methodologies to overcome
these challenges and have explored the dynamical properties
and topology of such flows, their observable spectral
characteristics remain largely unexplored, especially in the
context of thermally driven viscous winds.
}
{We investigate the spectral properties of both transonic
accretion and wind solutions for a broad range of parameters
and establish a connection between their global flow
topologies, shock transitions, and the resulting high-energy
emission.
}
{We employ a recently developed Implicit--Explicit methodology
to obtain global viscous radiative transonic solutions around
compact objects. This methodology circumvents the numerical
issues associated with integrating the stiff equations of
motion that arise in the presence of a realistic viscosity
prescription. The flow thermodynamics is described using an
equation of state with a variable adiabatic index, allowing a
self-consistent treatment of both non-relativistic and
relativistic temperature regimes. We compute the emergent
spectra in the presence of viscous heating and radiative
processes such as bremsstrahlung, synchrotron emission,
and their inverse-Comptonized counterparts, and examine the
effects of flow topology, standing shocks, and observer
inclination.
}
{Accretion and wind solutions exhibit fundamentally different
spectral characteristics. Accretion flows radiate predominantly
in the X-ray band, whereas thermally driven winds produce
substantially harder spectra dominated by Comptonized
synchrotron emission and peaking in the $\gamma$-ray regime.
For identical flow parameters, wind solutions are more luminous
than their accretion counterparts. Although accretion and wind
solutions exhibit markedly different spectral characteristics,
a common property of both is that the dominant contribution
to the emitted radiation arises from the innermost regions
of the flow. This work presents one of the first detailed
investigations of the observable spectral signatures of
thermally driven viscous transonic winds. We further examine
the role of shocks in both accretion and wind solutions,
finding that they substantially modify the radiative properties
of the flow, leading to distinct spectral features that may
serve as observational diagnostics of these transonic systems.
}
{}


   \maketitle
\nolinenumbers
\section{Introduction}
The theory of transonic flows around compact objects began with the seminal work of \cite{b52}, which laid the foundation for understanding both accretion and wind phenomena around gravitating astrophysical objects. Bondi’s analysis demonstrated that flows around compact objects are necessarily transonic. These transonic solutions were shown to be physically preferred, as they correspond to the highest-entropy solutions. His work established the first rigorous hydrodynamic framework for modeling spherically symmetric accretion and wind flows around a central mass.
However, it took two decades for accretion theory to attain widespread astrophysical significance. It was only after the discovery of quasars in the 1960s that the theory of accretion flows gained popularity. The only known Bondi accretion theory could not explain the high luminosities of these systems. It was soon realized that substantial angular momentum needs to be present in the flows, leading to the formation of rotating disks rather than purely spherical inflows. This realization culminated in the novel \cite{ss73} disk model. The disk was assumed to be geometrically thin and optically thick, with viscosity removing angular momentum outward, such that matter could spiral inward toward the compact object.
Their model provided the first comprehensive framework for disk accretion onto compact objects and remains a cornerstone of modern accretion theory.
Additionally, this model could successfully explain the thermal blackbody part of the observed spectra. However, this model suffered from several major drawbacks. First, it was incapable of explaining the non-thermal hard X-ray emission observed in many accreting systems. Furthermore, these flows did not incorporate the transonic nature of the accretion flows around compact objects.
In addition, \cite{le74} identified the presence of a secular
instability in the inner regions of these thin accretion disks. This instability could substantially alter the disk structure, potentially leading to the formation of a hot, gas-pressure-dominated, optically thin inner region. \cite{tp75} utilized this optically thin, high-temperature disk model to successfully explain the hard 100 keV X-ray emission of Cygnus X-1. It was soon concluded that the thin disk or \citeauthor{ss73} model is not unique and that there are other branches of accretion solutions.
One well-known class comprises advection-dominated accretion flows (ADAFs) \citep{begelamn78,katz77,i77}, where the heat generated in the accretion flow due to viscous dissipation or any other mechanism is not completely radiated away, but a part of it is trapped and advected inward with the flow toward the central object. \cite{ab88} considered ADAFs with high accretion rates, high optical depths, and moderate thickness ($H\simeq r$, where $H$ is the half-height and $r$ is the radius of the disk), also known as slim accretion disks. Thereafter, \cite{ny95,ab95} considered optically thin, geometrically thick ADAFs with very low accretion rates. Due to their low radiative efficiency, these disks were hot and are now famously known as radiatively inefficient accretion flows (RIAFs). This model could explain observations of low-luminosity active galactic nuclei (AGN) like Sgr A$^*$, obtained from the current state-of-the-art telescopes \citep{narayan88,yuan03,yuan14,white20}. Transonic ADAF solutions were studied by \cite{f87,lt80} for Schwarzschild BHs and by \cite{pa97,gp98} for Kerr BHs.
Some works dealing with these types of flows using both semi-analytical methods and simulations include \cite{c96a, naka96, bl03, t07, kc14, indu18, sc19a, santa22, sanjit24, s25}. These studies obtained solutions for general flow parameters and scanned a broad parameter space by solving the equations of motion self-consistently. However, these studies primarily focused on how the topology of the solutions changes in response to variations in the flow parameters. \cite{jk97,man97,man2000,scp20,sc22} extended the numerical framework and computed the spectra of the accretion solutions in order to understand the underlying physical processes and constrain the physical parameters of the system, such as the black hole mass and accretion rate.

In parallel with the development of accretion theory, \citealt[made a major contribution to astrophysical fluid dynamics through his landmark][]{p58} model of thermally driven stellar winds. Parker studied the expansion of the solar corona and demonstrated that the hot coronal gas could not remain in static equilibrium under solar gravity. Instead, the high thermal pressure naturally drives a continuous outward flow that accelerates from subsonic to supersonic speeds through a critical sonic point, much like the transonic transition described by \citeauthor{b52} for accretion, but in the opposite direction \citep{keto20}. This became the first theoretical explanation of the solar wind and established that outflows from stars are also inherently transonic phenomena. Parker’s solution showed that only the transonic branch yields a physically stable and realistic stellar wind, providing a hydrodynamic framework analogous to Bondi’s inflow solution. Together, Bondi’s accretion model and Parker’s wind theory laid the dual foundation for the study of transonic inflows and outflows in astrophysics, influencing later work on stellar winds, compact object outflows, and jet formation. Subsequent investigations substantially generalized Parker’s original framework \citep{mestel54,parker65,tim12,igar23,wind25}. Early extensions by \cite{Chamberlain1960, p63, burke68, ha70, mathews71} incorporated more realistic thermodynamics, non-isothermal effects, and magnetic field influences. Later studies expanded Parker-type transonic outflow theory to galactic winds \citep{b83, cc85}, AGN outflows \citep{bp82, b85}, and compact object winds \citep{pk04, tim12}. Modern numerical studies have further refined these solutions by including radiation driving, multidimensional effects, and relativistic corrections \citep{dyda17,fukue21,wp21,igar23}. A few studies have included recombination energy to drive stellar winds \citep{yq26,ssf26}. \cite{tim12} extended the classical Parker wind problem to thermally driven disk winds by developing a one-dimensional dynamical model for outflows along prescribed disk streamlines. They discussed different mechanisms driving the winds.
All these works highlight the crucial role of thermodynamics in determining the structure and viability of transonic solutions. 

Together, Bondi’s inflow solution and Parker’s outflow solution form the two fundamental branches of spherical transonic hydrodynamics around gravitating masses.
Unified treatments that simultaneously investigate both Bondi–Parker transonic branches within a common framework remain relatively rare.
\citet {ha70, blumenthal76, c96a, dyda17, keto20, ab22, sk25, s25} are among the studies that emphasize that inflow and outflow solutions are complementary aspects of the same hydrodynamic equations, differing primarily through boundary conditions.
Even fewer studies have explored the radiative and spectral properties of both these transonic accretion and wind solutions in a self-consistent manner \citep{mathews71}.
This gap serves as the primary motivation for the present work.
Here, we extend the previous work of \citet[\citetalias{s25} hereafter]{s25} and investigate the observable spectra for both accretion and wind flows. As discussed in
\citetalias{s25},
obtaining both accretion and wind transonic solutions in the presence of realistic viscosity is not trivial.
Integration in the inward direction of the equations of motion (EoM) from any boundary (e.g., from the outer boundary, far from the central object, or from the sonic point) is not possible. The solution becomes numerically unstable, and the problem was first reported by \cite{bl03}.
\citetalias{s25} developed an Implicit-Explicit (ImEx) scheme that enables robust inward integration of the EoM from the sonic point (SP, hereafter) and used it to obtain global viscous transonic accretion and wind flows. Using this same framework, the current work computes the corresponding observable spectra while incorporating relativistic corrections, Doppler effects, and observer inclination, thereby providing a more complete astrophysical characterization of unified transonic Bondi–Parker flows.

The paper is structured as follows: Section \ref{sec:maths} deals with modeling the system and the structure of the equations used. Section \ref{sec:methods} discusses the ImEx methodology used to obtain a sonic point and hence global transonic accretion and wind flows for a general set of constants of motion. Section \ref{sec:results} discusses the results obtained and the spectral analysis of the accretion and wind flows for a broad range of parameters. Finally, in Section \ref{sec:conclusions}, we conclude the work.

\section{Modeling}
\label{sec:maths}

This section discusses the mathematical framework required to model both accretion and wind flows. As
has
been mentioned before, this work is an extension of
\citetalias{s25}
and thus, the same set of equations
has
been used. For the sake of completeness, the equations are briefly summarized below. For an extensive discussion of the assumptions and equations,
refer to
\citetalias{s25}. Further details regarding the derivation and interpretation of some of the equations discussed below are provided in Appendix~\ref{app:equations}.
\begin{itemize}
\item Assumptions: The scaling system adopted throughout this work is $2G=\mbh=c=1$ (where $G$ is the gravitational constant, $\mbh$ is the mass of the compact object and $c$ is the speed of light in vacuum), such that velocity ($\vt$), radius ($r$) and time ($t$) are in units of $c$, $\rg=2G\mbh/c^2$ and $2G\mbh/c^3$, respectively. A cylindrical coordinate system ($r$, $z$ and $\phi$) is used. Axisymmetric conditions are imposed, reducing the set of 3D equations to 2D. Additionally, we have assumed hydrostatic equilibrium in the vertical direction. Thus, the $z$ coordinate is also a function of $r$. Hence, the fluid equations are solved in the equatorial plane. In the current work, we assume that the matter around the central object is completely ionized and charge neutral. A one-temperature flow is also considered. A discussion justifying these assumptions is provided in Appendix \ref{app:equations}.

\item Equation of State:
\cite{blumenthal76} pointed out that the transonic accretion and wind solutions cannot be expressed using a polytropic equation of state (EoS) of the form $P\propto\rho^\Gamma$, where $P$ is the gas pressure, $\rho$ the gas density and $\Gamma$ the adiabatic index. The adiabatic index $\Gamma$ cannot be kept fixed while describing trans-relativistic flows around compact objects. To smoothly connect the relativistic and non-relativistic regimes of flows, we consider in the current paper an EoS with variable $\Gamma$. This was given by \citeauthor{cr09} in 2009 (CREoS, hereafter). Details on the EoS are provided in Appendix \ref{app:equations}.

\item The gravitational field of the compact object is described using the pseudo-Newtonian potential proposed by \cite{pw80}. This potential effectively reproduces several important features of general relativity within a Newtonian framework, while significantly simplifying the mathematical treatment of the accretion flow (see Eq.~\ref{eq:pw}).

\item The mass accretion/outflow rate is given by:
\begin{equation}
\mdot=2\pi \rho |\vt| Hr
\label{eq:mdotdisc}
\end{equation}
where $H$ is the half-height of the flow (see Eq. \ref{eq:hh}).
For accretion, where the flow velocity is toward the central object or directed inward, $\vt$ is negative. Thus, the magnitude of accretion rate is also negative. For clarity, $\mdot$ is kept positive by utilizing the modulus of $\vt$.
\item The azimuthal component of the momentum balance equation:
\begin{equation}
\frac{d\lambda}{dr}+\frac{1}{2\rho H \vt r}\frac{d(r^2 \trp)}{dr}=0,
\label{eq:lambdaeq1}
\end{equation}
where $\lambda$ is the angular momentum and $\trp$ is the viscous stress, given by $\trpr=\eta r \cfrac{d\Omega}{dr}$.
Here, ${\Omega}$ is the angular velocity, and $\eta$ is the dynamical viscosity parameter (see Eq. \ref{eq:dynvisc}).
This viscosity prescription is physically more realistic since it explicitly depends on the radial gradient of angular velocity \citep{sanjit24,kc14,t07,bl03}.\\
\item The first law of thermodynamics is given by:
\begin{equation}
\frac{d\Theta}{dr}=-\frac{2\Theta}{2N+1}\left[ \frac{1}{\vt}\frac{d\vt}{dr}+\frac{5r-3}{2r(r-1)}\right]-\frac{\dq \tk}{\rho \vt (2N+1)},
\label{eq:flt}
\end{equation}
where $\Delta Q=Q^+-Q^-$, $N$ is the polytropic index (see Eq.~\ref{eq:gamma}) and $\tilde{K}$ comes from the EoS (see Eq.~\ref{eq:eos}). Here, $Q^+=Q_{\rm visc}+Q_{\rm compheat}$ is the total heating rate due to viscous dissipation and Compton heating. The cooling rate is $Q^-=\qbr+\qsy+\qcbr+\qcsy$, where the cooling contributions arise from bremsstrahlung, synchrotron emission, and their corresponding Comptonized components. All $Q$ terms are measured in units of erg cm$^{-3}$ s$^{-1}$. Detailed expressions for the emissivities associated with these radiative processes are provided in Section \ref{sec:rad}.
\item The reduced form of the radial component of the momentum balance equation is given by:
\begin{equation}
\dfrac{d\vt}{dr}=\dfrac{\as^2\left[\dfrac{2N}{2N+1} \dfrac{5r-3}{2r(r-1)}\right]+\dfrac{\lambda^2}{r^3}-\dfrac{1}{2(r-1)^2}+\dfrac{\dq}{\rho \vt (2N+1)}}{\vt \left[1 -\dfrac{\as^2}{\vt^2}\left( \dfrac{2N}{2N+1}\right)\right]}=\cfrac{\cal N}{\cal D}.
\label{eq:dvdr}
\end{equation}
Here, $\as^2=2\Gamma \Theta/\tilde{K}$ is the squared sound speed.
The above equation governs the transonic behavior of the accretion flow around compact objects and plays a central role in determining the global accretion and wind solutions (see Appendix \ref{app:spsp} for more details).

\item Integrating Eq.~\ref{eq:dvdr}, one obtains the generalized Bernoulli constant for a dissipative flow \citep{bl03}:
\begin{equation}
\dfrac{1}{2}\vt^2+h-\dfrac{\lambda^2}{2r^2}+\dfrac{\lambda \lambda_0}{r^2}-\dfrac{1}{2(r-1)}+{\cal Q}={E},
\label{eq:bernoullidisc}
\end{equation}
where ${\cal Q}=\int (Q_{\rm compheat}-Q^-)dr /(\rho \vt) $, $\lambda_0$ is the bulk angular momentum at $\rg$ and $h~=~(e+p)/\rho$ is the enthalpy. Unlike adiabatic flows, where the Bernoulli parameter remains strictly conserved, dissipative processes such as viscous transport and radiative cooling modify the energy content of the flow. Therefore, the above expression incorporates the cumulative effect of heating and cooling processes through the term $\mathcal{Q}$.
In the absence of cooling and with viscosity alone, the above equation can be simplified to the equation for the grand specific energy \citep{kc14},
\begin{equation}
\dfrac{1}{2}v^2+h-\dfrac{\lambda^2}{2r^2}+\dfrac{\lambda \lambda_0}{r^2}-\dfrac{1}{2(r-1)}={\mathbb{ E}}.
\label{eq:gse}
\end{equation}
\item The rate of specific entropy generation is given by:
\begin{equation}
\dot{\mathcal{S}}=\vt H r \exp \left(k_3\right) \Theta^{3 / 2}(3 \Theta+2)^{k_1}(3 \Theta+2 / \chi)^{k_2},
\label{eq:entropy}
\end{equation}
where $k_1=\cfrac{3(2-\xi)}{4}, k_2=\cfrac{3 \xi }{ 4}$ and $k_3=\cfrac{f-~\tk}{2 \Theta}$ \citep{ketal13}.
The entropy accretion rate is an important quantity for distinguishing physically acceptable solutions in the multiple sonic point regime. In the presence of multiple mathematically possible transonic branches, the physically preferred solution is expected to possess a larger entropy content, following the thermodynamic tendency of the system to evolve toward higher entropy states \citep{b52,bl03}. This criterion is particularly useful in selecting solutions connected through standing shock transitions, where, in accordance with the second law of thermodynamics, nature would prefer a solution with higher entropy.

\item Shock conditions: The formation of discontinuous shock transitions in the flow is examined using the Rankine–Hugoniot (RH) shock conditions, which arise from the conservation laws of hydrodynamics. Across the shock front, the conservation of mass flux, energy flux, angular momentum flux, and radial momentum flux must be simultaneously satisfied \citep{ll59} (see Appendix \ref{app:spshock} for more details).

\end{itemize}

\section{Radiative processes and spectral computation}
\label{sec:radspec}
In this work, we have considered four
radiative processes that are primarily responsible for cooling
the flow. These processes not only govern the dynamical
evolution of the system but also determine the characteristics
of the emitted spectra.
In this section, we first present the volumetric cooling rates used
in the conservation equations discussed above (see Eqs.~\ref{eq:flt} and \ref{eq:dvdr}). Then, we describe the
calculation of the local spectra and their
transformation to the observer's frame.

Before proceeding, we introduce a new variable $\thetae$ which is a fraction of the dimensionless temperature $\Theta$.
Although in the current work, the hydrodynamical solution is obtained using
a single-temperature, multispecies equation of state,
we estimate an effective electron temperature for the
radiative calculation following \citet{singh18}. This is done since using $\Theta$ in the computation would overestimate the cooling by a large factor and electrons are the ones which radiate. To obtain $\thetae$, we assume that the electron gas has the same polytropic index $N$ as the multispecies flow. The corresponding electron temperature is then
approximated by:
\begin{equation}
\te=
\left[
-\frac{2}{3}
+\frac{1}{3}
\sqrt{4-2\left(\frac{2N-3}{N-3}\right)}
\right]
\frac{\melec c^2}{\kb},
~~~ {\rm and},~
\thetae=\frac{\kb\te}{\melec c^2}.
\end{equation}
where $N$ is evaluated from the local hydrodynamical
solution. This prescription estimates the electron
temperature used in the radiative rates without
solving a separate electron energy equation.

\subsection{Radiative cooling rates ($Q^-$)}
\label{sec:rad}
The four radiative processes considered are bremsstrahlung and synchrotron emission, and their Comptonized components. These processes remove energy from the flow.
The corresponding volumetric cooling rates, denoted by $Q^{-}$, have units of $\mathrm{erg\,s^{-1}\,cm^{-3}}$ and are discussed below.

\subsubsection{Bremsstrahlung emission}
The bremsstrahlung cooling rate is written as
\citep{wl89,naka96}:
\begin{equation}
\qbr = \frac{3}{8\pi}
\alpha_f\melec c^3\sigma_T\ndpro^2
F_{\rm br},
\label{eq:qbr}
\end{equation}
where $\alpha_f\simeq1/137$ is the fine-structure
constant and
$\sigma_T$
is the Thomson scattering cross-section.
The dimensionless cooling function is
$F_{\rm br}
=
F_{\elec\pro}
+
F_{\elec\elec}
+
F_{\elec\pos}$, where the first contribution includes electron--proton interactions, the second includes
electron--electron interactions, and the third represents electron--positron
bremsstrahlung. Their expressions are
\citep{sven82,wl89,straub12,yarza20}
\begin{align}
F_{\elec\pro}
&=
(1+2z)
\begin{cases}
\begin{aligned}
&\dfrac{32}{3}
\left(\dfrac{2\thetae}{\pi}\right)^{1/2}\\
&\quad\times
\left(1+1.781\thetae^{1.34}\right),
\end{aligned}
& \thetae\leq1,
\\[8pt]
\begin{aligned}
&12\thetae
\left[
\ln(2\etael\thetae+0.48)
+\dfrac{3}{2}
\right],
\end{aligned}
& \thetae>1,
\end{cases}
\\[12pt]
F_{\elec\elec}
&=
\left[z^2+(1+z)^2\right]
\notag\\
&\quad\times
\begin{cases}
\begin{aligned}
&\dfrac{20}{9\sqrt{\pi}}
(44-3\pi^2)\thetae^{3/2}\\
&\quad\times
\bigl(1+1.1\thetae+\thetae^2\\
&\qquad\quad-1.25\thetae^{5/2}\bigr),
\end{aligned}
& \thetae\leq1,
\\[8pt]
24\thetae
\left[
\ln(2\etael\thetae)+1.28
\right],
& \thetae>1,
\end{cases}
\\[12pt]
F_{\elec\pos}
&=
z(1+z)
\begin{cases}
\begin{aligned}
&2^{3/2}\dfrac{32}{3}
\left(\dfrac{2\thetae}{\pi}\right)^{1/2}\\
&\quad\times
\left(1+1.7\thetae^{1.5}\right),
\end{aligned}
& \thetae\leq1,
\\[8pt]
48\thetae
\left[
\ln(2\etael\thetae)+\dfrac{5}{4}
\right],
& \thetae>1.
\end{cases}
\end{align}

Here, $z=\ndpos/\ndpro$ is the positron-to-proton
number density ratio, and
$\thetae=\kb\te/(\melec c^2)$ is the dimensionless
electron temperature. The constant
$\etael=\exp(-\gamma_E)\simeq0.56146$ is defined
in terms of the Euler--Mascheroni constant,
$\gamma_E\simeq0.57722$. It should be noted that the current work considers charge neutrality, which requires
$\ndelec=\ndpro+\ndpos$ at every radius.

\subsubsection{Comptonized bremsstrahlung}

Bremsstrahlung soft photons can gain energy through
inverse Compton scattering by hot electrons.
The cooling rate for this process is given by,
\begin{equation}
\qcbr
=
{\cal A}_{\rm C,br}\qbr,
\end{equation}
where ${\cal A}_{\rm C,br}$ is the Compton enhancement
factor, which is expressed as \citep{wl89,naka96}:
\begin{equation}
{\cal A}_{\rm C,br}
=
\frac{3}{4}f_b
\left[
\ln\left(
\frac{\thetae}{x_{\rm br,m}}
\right)
\right]^2.
\label{eq:acbr}
\end{equation}
Here, $f_b$ is the fraction of bremsstrahlung photons
scattered into the Wien peak, and
$x_{\rm br,m}=h\nu_{\rm br,m}/(\melec c^2)$
is the dimensionless threshold photon energy above
which photons can be scattered into this peak.
We evaluate $f_b$ and $x_{\rm br,m}$ using the
prescription described by \cite{naka96}.

\subsubsection{Synchrotron emission}
The acceleration of electrons in a magnetic field gives rise
to synchrotron emission. In the absence of a magnetohydrodynamical treatment in the current work, we assume the magnetic fields to be stochastic and in equipartition with the gas pressure. Thus, $P_{\rm mag}
={B^2}/({8\pi})=\beta P_{\rm gas}$, where $0 < \beta < 1$, so that the magnetic
pressure remains below its equipartition value. The field
strength $B$ is determined from this relation. The synchrotron
cooling rate is approximated by
\citep{ny95,wz00}:
\begin{equation}
\qsy
=
\frac{2\pi\melec\thetae\nu_{\rm t}^{3}}
{3r\rg}.
\label{eq:syn}
\end{equation}
Here, $r$ is the dimensionless radius in units of
$\rg=2G\mbh/c^2$. The factor $\rg$ restores the
physical length required in the volumetric cooling
rate. The turnover frequency $\nu_{\rm t}$ separates
the self-absorbed and optically thin parts of the
synchrotron spectrum. Below this frequency, the
radiation approaches the Rayleigh--Jeans limit.
We determine $\nu_{\rm t}$ using the prescription
of \cite{wz00}, which incorporates the magnetic
field strength and the local plasma properties.

\subsubsection{Comptonized synchrotron emission}

Synchrotron photons provide an additional source of
seed photons for inverse Compton scattering.
The corresponding cooling contribution is
\begin{equation}
\qcsy
=
{\cal A}_{\rm C,syn}\qsy.
\end{equation}
The Compton enhancement
factor is given by \citep{wz00}
\begin{equation}
\begin{split}
{\cal A}_{\rm C,syn}
&=
3\varphi_{\rm C}
\left(
\frac{x_{\rm t}}{\thetae}
\right)^{\alpha_{\rm C}-1}
\\
&\quad\times
\left[
\Gamma_{\rm inc}
\left(
1-\alpha_{\rm C},
\frac{x_{\rm t}}{\thetae}
\right)
+
\frac{
6\Gamma_{\rm fn}(\alpha_{\rm C})P_{\rm sc}
}{
\Gamma_{\rm fn}(2\alpha_{\rm C}+3)
}
\right],
\end{split}
\label{eq:acsyn}
\end{equation}
where $x_{\rm t}=h\nu_{\rm t}/(\melec c^2)$ is the dimensionless turnover photon energy. The temperature-dependent factor $\varphi_{\rm C}$ specifies the normalization of the Comptonized spectrum. The functions $\Gamma_{\rm inc}(a,x)$ and $\Gamma_{\rm fn}(a)$ denote incomplete and complete gamma functions, respectively.
The Compton spectral index is $\alpha_{\rm C}
=
-{\ln P_{\rm sc}}/{\ln A_{\rm sc}}$,
where $P_{\rm sc}$ is the scattering probability and
$A_{\rm sc}$ is the mean photon energy amplification
factor per scattering. We evaluate these quantities using the expressions given in \cite{wz00}.

\subsection{Computation of the emergent spectra for accretion and wind flows}
\label{sec:local_spectra}
We discuss here the computation of the total observable spectra. The first step involves computing the local spectra using the local thermodynamic quantities and then transforming them into the distant observer's frame, with the observer at an angle $\thetai$ relative to the flow axis. The spectrum thus obtained is for a given radius. We need to integrate this spectrum throughout the flow between the inner and outer boundaries to obtain the composite spectra for accretion and wind flows.

\subsubsection{Computation of local spectra}

To obtain the spectra in the fluid rest frame, or the local spectra, we use the local
thermodynamic values of the
accretion and wind solutions. Following
\cite{man97,man2000}, we approximate the flow at
each radius as a locally isothermal, plane-parallel
atmosphere. The unscattered radiation is computed
by solving the radiative diffusion equation in the vertical direction, while the Comptonized or scattered part is treated separately. We therefore follow the steps given below.
\begin{enumerate}
    \item Compute the unscattered radiation.\\
We use the prescription adopted by \cite{man97} for solving the radiative diffusion equation for  unscattered bremsstrahlung and
synchrotron photons generated inside the flow.  The emergent flux thus obtained is:
\begin{equation}
\fnuunsc(r,\nu)
=
\frac{2\pi}{\sqrt{3}}B_{\nu}(\te)
\left[
1-\exp\left(-2\sqrt{3}\tau_{\nu}^{*}\right)
\right],
\label{eq:unscattered_flux}
\end{equation}
where $B_{\nu}$
is the Planck function. The vertical absorption
optical depth is $\tau_{\nu}^{*}=({\sqrt{\pi}}/{2})\kappa_{\nu}(0)H\rg$, where $\kappa_{\nu}(0)$ is the absorption coefficient at the equatorial plane. Kirchhoff's law gives $\kappa_{\nu}=j_\nu/(4\pi {B_{\nu}})$, where $j_\nu={\jnubr+\jnusyn}$, with $\jnubr$ and $\jnusyn$ denoting the bremsstrahlung and synchrotron emissivities, respectively.
The emissivities discussed below are integrated over
solid angle and are expressed in $\mathrm{erg\,s^{-1}\,cm^{-3}\,Hz^{-1}}$. \\
\begin{enumerate}
    \item The bremsstrahlung emission coefficient is \citep{straub12,man97}:
\begin{equation}
\jnubr
=
{\qbr}
\bar{G}
\exp\left(
-\frac{h\nu}{\kb\te}
\right),
\label{eq:jnu_br}
\end{equation}
where $h$ is Planck’s constant, $\nu$ is the photon frequency, and $\bar{G}$ is the Gaunt factor, given following the convention of \cite{rl79,man97}:
\begin{equation}
\bar{G}
=
\frac{h}{\kb\te}
\begin{cases}
\displaystyle
\left(
\frac{3}{\pi}
\frac{\kb\te}{h\nu}
\right)^{1/2},
& h\nu>\kb\te,
\\[9pt]
\displaystyle
\frac{\sqrt{3}}{\pi}
\ln\left(
4\etael\frac{\kb\te}{h\nu}
\right),
& h\nu\leq\kb\te.
\end{cases}
\label{eq:bremsstrahlung_kernel}
\end{equation}

\item The synchrotron emission coefficient is \citep{wz00}:
\begin{equation}
\begin{split}
\jnusyn
&=
\frac{4\pi\,2^{1/6}\pi^{3/2}e^2\ndelec\nu}
{3^{5/6}cK_2(1/\thetae)\chi_{\rm syn}^{1/6}}
\\
&\quad\times
g_{\rm syn}(\thetae,\chi_{\rm syn})
\exp\left[
-\left(\frac{9\chi_{\rm syn}}{2}\right)^{1/3}
\right].
\end{split}
\label{eq:jnu_syn}
\end{equation}
Here, $\chi_{\rm syn}={\nu}/({\nu_{\rm B}\thetae^2})$ is a dimensionless
frequency variable and $\nu_{\rm B}={eB}/({2\pi\melec c})$
is the cyclotron frequency. The function $K_2$ is the modified
Bessel function of the second kind, while
$g_{\rm syn}$ denotes the synchrotron correction factor
described by \cite{wz00}.\\

\end{enumerate}

\item Compute the Comptonized spectra.\\
\begin{enumerate}
    \item Comptonized bremsstrahlung: We use the prescription of \cite{straub12}, which is given by:
    \begin{equation}
\begin{split}
\fnubcomp
&=
\jnubr H \rg 3\eta_1\thetae\,
\Biggl\{
\left(\frac{1}{3}
-\frac{x_{\rm t}}{3\thetae}\right)
\\
&\quad-
\frac{1}{\eta_2+1}
\left[
\left(\frac{1}{3}\right)^{\eta_2+1}
-
\left(\frac{x_{\rm t}}{3\thetae}\right)^{\eta_2+1}
\right]
\Biggr\}.
\end{split}
\end{equation}
Here, $x_{\rm t}=h\nu_{\rm t}/(\melec c^2)$ is the
dimensionless turnover photon energy. The coefficients
are defined as
$\eta_1={P_{\rm sc}(A_{\rm sc}-1)}/({1-P_{\rm sc}A_{\rm sc}})$, $\eta_2=\alpha_{\rm C}-1$.\\
\item Comptonized synchrotron spectrum:
Following \cite{wz00}, the scattered synchrotron
spectrum is approximated by the sum of a cut-off
power-law component and a Wien component. The Comptonized synchrotron flux is written as:
\begin{equation}
\begin{split}
\fnuscomp(r,\nu)
&=
\Biggl[
N_{{\rm P},\nu}
\left(
\frac{x}{\thetae}
\right)^{-\alpha_{\rm C}}
+
N_{{\rm W},\nu}
\left(
\frac{x}{\thetae}
\right)^3
\Biggr]
\\
&\quad\times
\exp\left(
-\frac{x}{\thetae}
\right),
\qquad
x\geq x_{\rm t}.
\end{split}
\label{eq:compton_syn_spectrum}
\end{equation}
where the normalizations satisfy
$
\frac{N_{{\rm W},\nu}}{N_{{\rm P},\nu}}
=
\frac{
\Gamma_{\rm fn}(\alpha_{\rm C})P_{\rm sc}
}{
\Gamma_{\rm fn}(2\alpha_{\rm C}+3)
}.$\\
\end{enumerate}

\item Compute the total emergent flux in the fluid rest frame.\\

At each radius and frequency, the emergent spectrum is given by
\begin{equation}
\begin{split}
F_{\nu,\rm em}(r,\nu)
&=
\fnuunsc(r,\nu)
+\fnubcomp(r,\nu)
+\fnuscomp(r,\nu).
\end{split}
\label{eq:total_local_flux}
\end{equation}

\end{enumerate}

\subsubsection{Computation of the observed spectra}
\label{sec:observed_spectra}
Here, we compute the spectrum received by a distant
observer located at a distance $D$ from the source,
whose line of sight makes an angle $\thetai$ with
the axis of the rotating flow. We account for Doppler
shifts due to fluid motion and gravitational redshift.
The local radiative calculation described above provides the emitted
surface flux $F_{\nu,\rm em}$ (see Eq.~\ref{eq:total_local_flux}).
To relate this surface flux to the emitted specific
intensity, we use:
\begin{equation}
I_{\nu, \rm em}(\mu_{\rm em})
=
\frac{F_{\nu,\rm em}}{\pi}
\Upsilon(\mu_{\rm em}),
\end{equation}
where $\mu_{\rm em}$ is the cosine of the angle
between the photon direction and the outward surface
normal, measured in the fluid rest frame. $\Upsilon(\mu_{\rm em})$
describes the angular distribution of the emitted radiation \citep[Eq. D20]{li2005}.
We adopt the normalized electron-scattering limb-darkening
approximation,
\begin{equation}
\Upsilon(\mu_{\rm em})
=
\frac{1}{2}+\frac{3}{4}\mu_{\rm em}.
\label{eq:upem}
\end{equation}
We can assume $\mu_{\rm em}=\delta \cos \thetai$, where the Doppler factor $\delta$ is given by \cite{shap73}:
\begin{equation}
\delta=
\frac{\sqrt{1-\vtot^2}}
     {1-\vtot\cos\theta'},
\end{equation}
where $\vtot$ is the total fluid speed in units of $c$. For equatorial motion containing
radial and azimuthal components, the total fluid speed satisfies $\vtot^2=v_r^2+v_\phi^2$, where $v_r\simeq \vt$ and
$v_\phi\simeq\lambda/r$. $\theta'$ is the
angle between the inward fluid velocity and the photon
propagation direction, both measured in the local
stationary frame. This angle satisfies
\begin{equation}
\vtot\cos\theta'
=
\overrightarrow{\vtot}\cdot
\hat{\vec{n}}_{\rm stat}.
\end{equation}
Here, $\hat{\boldsymbol{n}}$ is the photon propagation unit
vector in that frame.
For equatorial motion, we obtain
\begin{equation}
\vtot\cos\theta'
\simeq
\sin\theta_i
\left[
v_r\cos\phi-
v_\phi\sin\phi
\right].
\end{equation}
Here, \(\phi\) is the azimuthal position of the emitting fluid element around the flow axis, measured in the equatorial plane. It ranges from $0$ to \(2\pi\). \\

Now, we transform the radiation from the fluid rest
frame to the local stationary frame. The photon
frequency and specific intensity satisfy \citep{jk97,kj99},
\begin{equation}
\nu_{\rm stat}=\delta\nu_{\rm em},
\qquad
I_{\nu,\rm stat}
=
\delta^3 I_{\nu,{\rm em}},
\end{equation}
Next, we account for the gravitational redshift between
the local stationary observer at the emission radius
$r$ and a stationary observer at infinity. The observed
frequency is
\begin{equation}
\nu_{\rm obs}
=
\nu_{\rm stat}\sqrt{1-\frac{1}{r}}
=
g\nu_{\rm em},
~~~
{\rm where}~g\equiv
\delta{\sqrt{1-\frac{1}{r}}}
     .
\end{equation}

\noindent Conservation of $I_\nu/\nu^3$ along each
photon trajectory gives:
\begin{equation}
I_{\nu, {\rm obs}}
=
g^3I_{\nu,{\rm em}}
\end{equation}
The observed spectral luminosity is obtained by integrating
the specific intensity over the solid angle subtended
by the source at the observer:
\begin{equation}
\begin{split}
L_{\nu_{\rm obs}}
&=4\pi D^2
\int I_{\nu,\rm obs}\cos \thetai\,d\Omega_{\rm obs}
\end{split}
\end{equation}
where the solid
angle subtended by a surface element of the flow is, $
d\Omega_{\rm obs}
=
{\rg^{2}r\,dr\,d\phi}/{D^2}.
$

\section{Methodology to obtain global transonic solutions}
\label{sec:methods}
\citetalias{s25} introduced, for the first time, a robust numerical framework to obtain global transonic accretion and wind solutions in the presence of realistic dissipative processes. The study also highlighted the inherent difficulties associated with solving the EoM for viscous and radiatively dissipative accretion flows. In such systems, the strong coupling between hydrodynamic variables and dissipative source terms often makes the governing equations highly stiff and numerically unstable. Consequently, the conventional explicit integration techniques generally fail to produce physically meaningful global solutions \citep{bl03}. To overcome these difficulties, \citetalias{s25} employed an Implicit--Explicit (ImEx) integration scheme, which combines the stability of implicit methods with the computational efficiency of explicit schemes. This approach enables successful integration of the dissipative EoM across critical regions of the flow and allows the construction of all possible global transonic topologies for both accretion and wind solutions. The method is capable of reproducing smooth transonic flows as well as solutions containing standing shock transitions. While \citetalias{s25} primarily focused on the hydrodynamic structure and topology of dissipative transonic flows, the present work concentrates on investigating their corresponding spectral properties and radiative signatures. Nevertheless, before discussing the spectral analysis, it is essential to briefly outline the numerical procedure adopted for locating the SP(s) and subsequently constructing the global transonic solutions using the ImEx formalism. More details are provided in \citetalias{s25}.

Obtaining transonic solutions involves two steps: (1) finding the sonic points (SPs) and (2) integrating from each SP inward and outward to obtain global accretion and wind solutions.
\subsection{Finding SP(s): IRM-SP-RV technique}
This first step is not trivial due to the presence of viscosity and radiative processes. The methodology for obtaining sonic points (SPs) has been discussed in detail in \cite{sk25}. \citetalias{s25} further extended this formalism to include realistic viscosity (RV), which is also adopted in the present work. The method is termed IRM-SP-RV ({Iterative Relaxation Method to locate SPs with Realistic Viscosity}). It iteratively solves the dissipative equations of motion to obtain physically consistent SPs and the corresponding global transonic solution (TS). The main steps involved in the procedure are discussed below.

\begin{figure}
	\includegraphics[width=1.2\columnwidth,  trim={3.7cm 11.5cm 3.5cm 7.cm},clip]{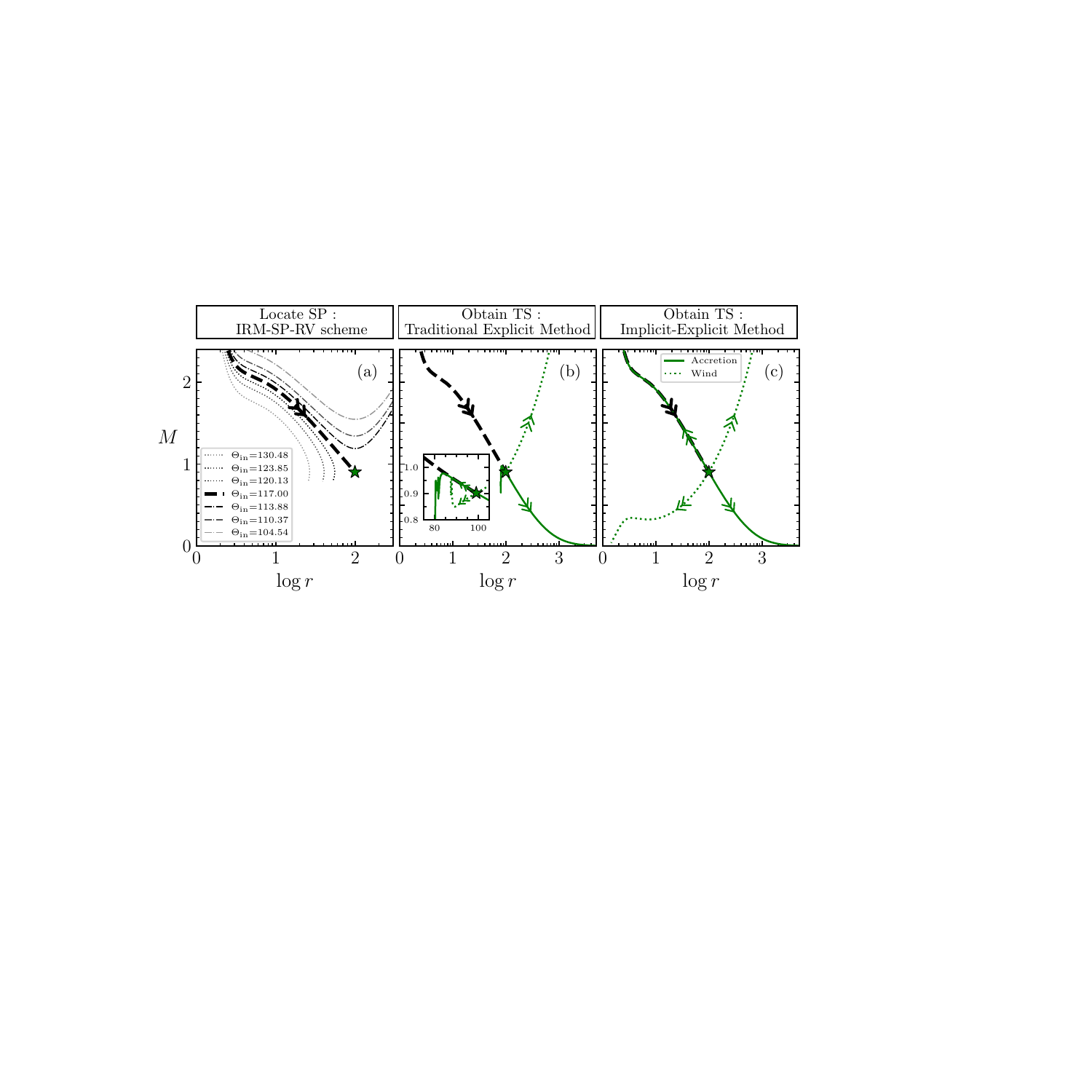}
    \caption{Methodology to obtain a sonic point (SP) and a transonic solution (TS). (a) IRM-SP-RV technique to locate an SP (green star), (b) failure of the traditional explicit method to obtain a global TS and (c) success of the ImEx scheme in obtaining global accretion (solid green curve) and wind (dotted green curve) solutions. The direction of flow is indicated by double arrows. The flow parameters are:
     $E=1.001,~\lambda_0=1.35,~\alpha=0.03,~\beta=0.01,~\mdot=0.1\medd,~\mbh=10\msolar$ and $\xi=1.0$.}
    \label{fig:methodology}
\end{figure}

\begin{enumerate}
\item Supply constants of motion: the Bernoulli parameter ($E$), bulk angular momentum at $\rg$ ($\lambda_0$), \citeauthor{ss73} viscosity parameter ($\alpha$), mass accretion/outflow rate ($\mdot$), mass of the central object ($\mbh$), composition parameter ($\xi$) and plasma $\beta$ parameter, which is required to determine the magnetic field and compute synchrotron emission and its Comptonization.
\item Identify the boundary and obtain boundary values: Since the singularity is at $\rg$, $\rin =1.001\rg$ is assumed to be the inner boundary. Focusing on the accretion branch, other boundary values are easy to obtain. As $\rin \rightarrow \rg$, infall timescales are shorter than any other timescale because $\vt$ is very large and matter is not given enough time to interact or radiate. Thus, $E\simeq {\mathbb E}$ (see Eq.~\ref{eq:gse}), assuming negligible dissipation. Then, $\vin$ can be expressed in an algebraic form. This algebraic form requires a value of $\thetain$. In this step, an initial guess for $\thetain$ is supplied, which will be updated in the upcoming steps.
\item Integrate the EoM: Using $\rin$, $\vin$, $\thetain$ (the initial guess from step 2) and the CoM (step 1), the EoM ($d\lambda/dr$, $d\vt/dr$ and $d\Theta/dr$, \ie Eqs. \ref{eq:lambdaeq1}, \ref{eq:dvdr}, \ref{eq:flt}, respectively) are integrated in the forward direction. The solution does not necessarily pass through an SP and may instead be either a multi-valued branch (MVB) solution or a supersonic branch (SB) solution.
\item Use the IRM-SP-RV scheme: $\thetain$ is updated and steps 2 and 3 are repeated until the solution relaxes and passes through an SP \citep{press86,jiao25}.
\item Check for MSPs: For a given set of CoM, MSPs may exist as has been discussed before. To search for other SPs, $\thetain$ is changed by a large factor and steps 2--4 are followed. It should be noted that MSPs arise for certain combinations of CoM.
\end{enumerate}
Using the above steps, SP(s) can be located. Fig.~\ref{fig:methodology}, panel (a), illustrates the IRM-SP-RV technique. $E=1.001,~\lambda_0=1.35,~\alpha=0.03,~\beta=0.01,$ $\mbh=10\msolar$, $~\mdot=0.1\medd$ ($\medd$ is the Eddington accretion/outflow rate for a compact object of mass $\mbh$ and is given by $\medd=1.39\times 10^{18}\mbh/\msolar$~g/s), and $\xi=1.0$ are the CoM used. $\thetain$ is varied (step 4) over different values, ranging from 104.54 to 130.48. It is to be noted that $\Theta$ is a dimensionless temperature and is normalized with units of $\melec c^2/\kb=5.93\times 10^9$K. For lower values of $\Theta$, the solution obtained is an SB (dashed-dot curves), while for higher values, the solution is an MVB (dotted curves), both of which are unphysical. Thus, somewhere between these two limits, the transonic solution (TS) is expected to exist. In this case, the TS is obtained at $\thetain=117.0$ (thick dashed black curve) and passes through an SP marked by a green star. The direction of integration is denoted by double black arrows. After obtaining the location of the SP using the IRM-SP-RV technique, the second step is to integrate inward and outward from the SP to obtain global accretion and wind solutions. This process is discussed below.

\subsection{Obtaining global transonic solutions: ImEx methodology}
The EoM can be integrated successfully in the forward direction using any traditional explicit integration scheme (e.g., the Cash--Karp 5$^{\rm {th}}$-order Runge--Kutta scheme as used in \cite{sk25}). However, a problem arises when integrating in the backward or inward direction ($dr<0$), which was first reported by \cite{bl03}. Thereafter, \citetalias{s25} extensively investigated the issue.
The failure of integration was attributed to the presence of stiff terms in the equation for $d\lambda/dr$ (Eq.~\ref{eq:lambdaeq1}). When a realistic viscosity was not used, integration was possible, as found in \cite{sk25}. \citetalias{s25} developed an Implicit-Explicit (ImEx) scheme to address this issue. This scheme employs implicit integration of the angular momentum equation only, while the other EoM ($dv/dr$ and $d\Theta/dr$) are integrated explicitly. This is done in order to increase both efficiency and accuracy. Thus, the ImEx methodology uses both implicit and explicit methods simultaneously. Additionally, the step size is not fixed and adapts to the slopes of the solution---the steeper the solution, the smaller the step size. This scheme has successfully generated all topologies of global solutions. For elaborate discussion, refer to \citetalias{s25}.

Fig.~\ref{fig:methodology}, panel (b), illustrates the issue of integration using the traditional explicit methods. While integration of the EoM is possible in the forward or outward direction ($dr>0$), the inward-direction integration fails. The double green arrows denote the direction of integration. Even the supersonic part of the accretion solution, plotted using a thick black dashed curve, cannot be traced back.
The ImEx scheme, when used, can successfully integrate the EoM in both the forward and backward directions. This is shown in panel (c). The thick black dashed curve is traced back, indicating the efficiency and accuracy of the ImEx methodology developed in \citetalias{s25}. The solid green curve is the accretion solution, which is subsonic at infinity and supersonic near the horizon. The green dotted curve indicates the wind solution, which is subsonic near the horizon and supersonic at infinity.

\section{Results}
\label{sec:results}
In this section, we present the global solutions for both accretion and wind flows and examine their corresponding spectral properties. Unless stated otherwise, all spectra are computed for a face-on observer with an inclination angle of $\theta_i = 0^\circ$. Throughout this section, solid curves denote accretion solutions, while dashed curves represent wind solutions. The outer and inner sonic points are marked by star symbols ($\rco$) and filled circles ($\rci$), respectively. The direction of the flow is indicated by arrows along the solution curves.

\subsection{Typical solution and spectra of accretion and wind flows}

\begin{figure}
	\centering
    \includegraphics[width=1.\columnwidth,  trim={1.cm 6.cm 5.cm 7.2cm},clip]{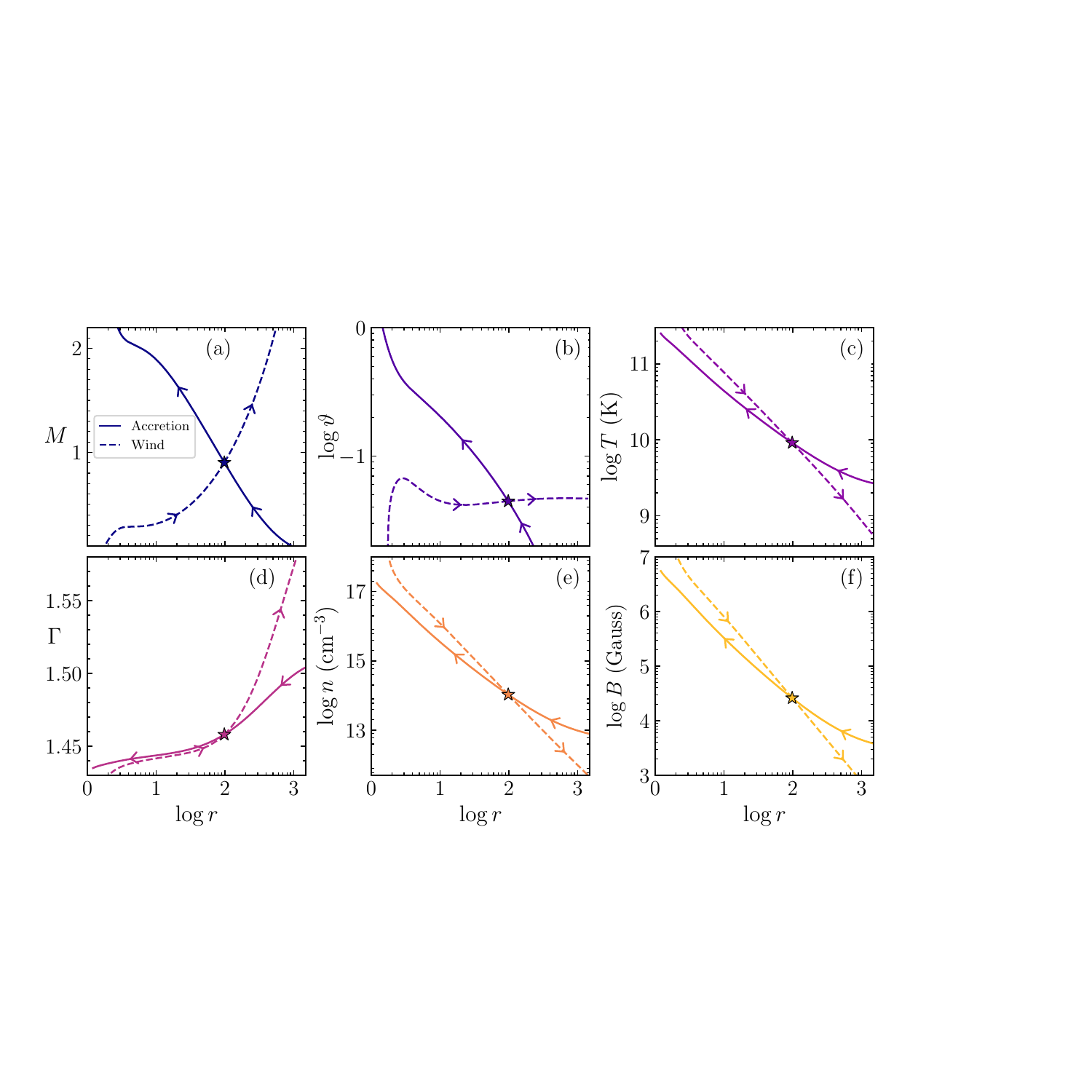}
    \caption{Typical global transonic solutions for accretion (solid curves) and wind (dashed curves) and their flow parameters: (a) Mach number ($M$), (b) velocity ($\vt$), (c) temperature ($T$), (d) adiabatic index ($\Gamma$), (e) number density ($n$) and (f) magnetic field ($B$). The direction of flow is given by single arrows and the outer sonic point is marked using a star. The flow parameters are: $E=1.001,~\lambda_0=1.4,~\alpha=0.01,~\beta=0.1$, $\mdot=0.1\medd$, $\mbh=10\msolar$, $\xi=1.0$.}
    \label{fig:sol}
\end{figure}

Fig.~\ref{fig:sol} shows the global transonic accretion solution
(solid curves) and wind solution (dashed curves), together with the
corresponding flow variables, for the CoM parameter set
$E=1.001$, $\lambda_0=1.4$, $\alpha=0.01$, $\beta=0.1$,
$\mdot=0.1\medd$, $\mbh=10\msolar$, and $\xi=1.0$.
Panel (a) shows the Mach number, $M=v/\as$, while panels (b)--(f)
show $\vt$, $T$ in Kelvin, $\Gamma$, $n$ in cm$^{-3}$, and $B$ in
Gauss, respectively.

In all panels, the solid curve represents the accretion branch. The
accreting matter starts with subsonic velocity at large radii and,
as it moves inward, crosses a sonic point, marked by a colored star,
before entering the horizon supersonically. The opposite behavior is
obtained for the wind branch, shown by the dashed curve: the wind is
subsonic near the compact object and becomes supersonic at large
distances. For the chosen set of flow parameters, the transonic
transition occurs through an outer X-type sonic point, $\rco$,
since the sonic point forms far from the central object.

The formation and location of a sonic point are governed by the
relative behavior of the radial velocity, $\vt$, and the sound speed,
$\as$. Since $\as$ is determined by the local temperature, $T$, panels
(b) and (c) show $\vt$ and $T$, respectively, in order to clarify the
physical origin of the sonic transition in both accretion and wind
solutions.

As shown in panel (b), the accretion velocity $\vt$ remains very low,
$\vt \lesssim 10^{-2}$, at large radii, but increases monotonically as
the flow moves toward the central object, attaining large values near
the horizon. The temperature follows a qualitatively similar trend
(panel c, solid curve), increasing inward; however, its gradient is
considerably weaker than that of $\vt$. This is expected because the
dominant effect of gravity is to accelerate the infalling matter and
thereby increase its kinetic energy, whereas the temperature increase
is produced indirectly through compression and dissipative heating.
In contrast, the wind branch exhibits a distinct velocity profile
(panel b, dashed curve). The wind accelerates rapidly immediately
after being launched from the hot inner region, where the pressure
gradient is large. After this initial acceleration, however, $\vt$
decreases gradually. This behavior can be understood as a local
post-launch deceleration: the wind is still climbing out of the strong
gravitational potential of the central object, while the pressure
driving weakens as the gas expands and cools. Consequently, part of
the kinetic energy acquired near the launching region is used to
overcome gravity, leading to a decrease in $\vt$. This decrease does
not contradict the transonic nature of the wind, since the sound speed
$\as$ also decreases with temperature. The Mach number
continues to increase since $\as\propto \sqrt{T}$ decreases faster than
$\vt$ (see panel c, dashed curve). Such non-monotonic velocity profiles
are known to occur in generalized Parker-type and rotating transonic
wind solutions \citep{tim12}. At larger radii, the wind velocity gradually approaches an approximately constant terminal value.

The variation of the adiabatic index, $\Gamma$, is shown in panel (d). The profile of $\Gamma$ is anti-correlated with the temperature profile displayed in panel (c). For the accretion branch, the flow begins at large radii with sub-relativistic temperatures, corresponding to $\Gamma \sim 1.5$, and gradually becomes more relativistic as it approaches the central object, resulting in a lower value of $\Gamma \sim 1.44$. The wind branch exhibits the opposite behavior: the outflow originates from the hot inner region with relativistic temperatures and, as it expands and cools, transitions to a sub-relativistic state, with $\Gamma$ increasing to $\sim 1.6$ at large distances.

The number density profile is shown in panel (e). Owing to the converging nature of the accretion flow, the density increases monotonically toward the central object. In contrast, the wind branch represents a diverging outflow, causing the density to decrease with increasing distance from the compact object.
The radial variation of the magnetic field strength, $B$, is presented in panel (f). The magnetic field is assumed to be stochastic in nature, and the magnetic pressure is taken to be proportional to the gas pressure through the plasma-beta parameter, $\beta$. Consequently, $B^2 \propto n$ and $T$. For the present solution, we adopt $\beta = 0.1$, implying that the magnetic pressure constitutes $10\%$ of the gas pressure at every radius. As a result, the radial profile of $B$ reflects the combined variations of both density and temperature throughout the flow.

\begin{figure}[h!!!!!!!!!]
	\includegraphics[width=1.\columnwidth,  trim={0.cm 5.1cm 4.8cm 6.9cm},clip]{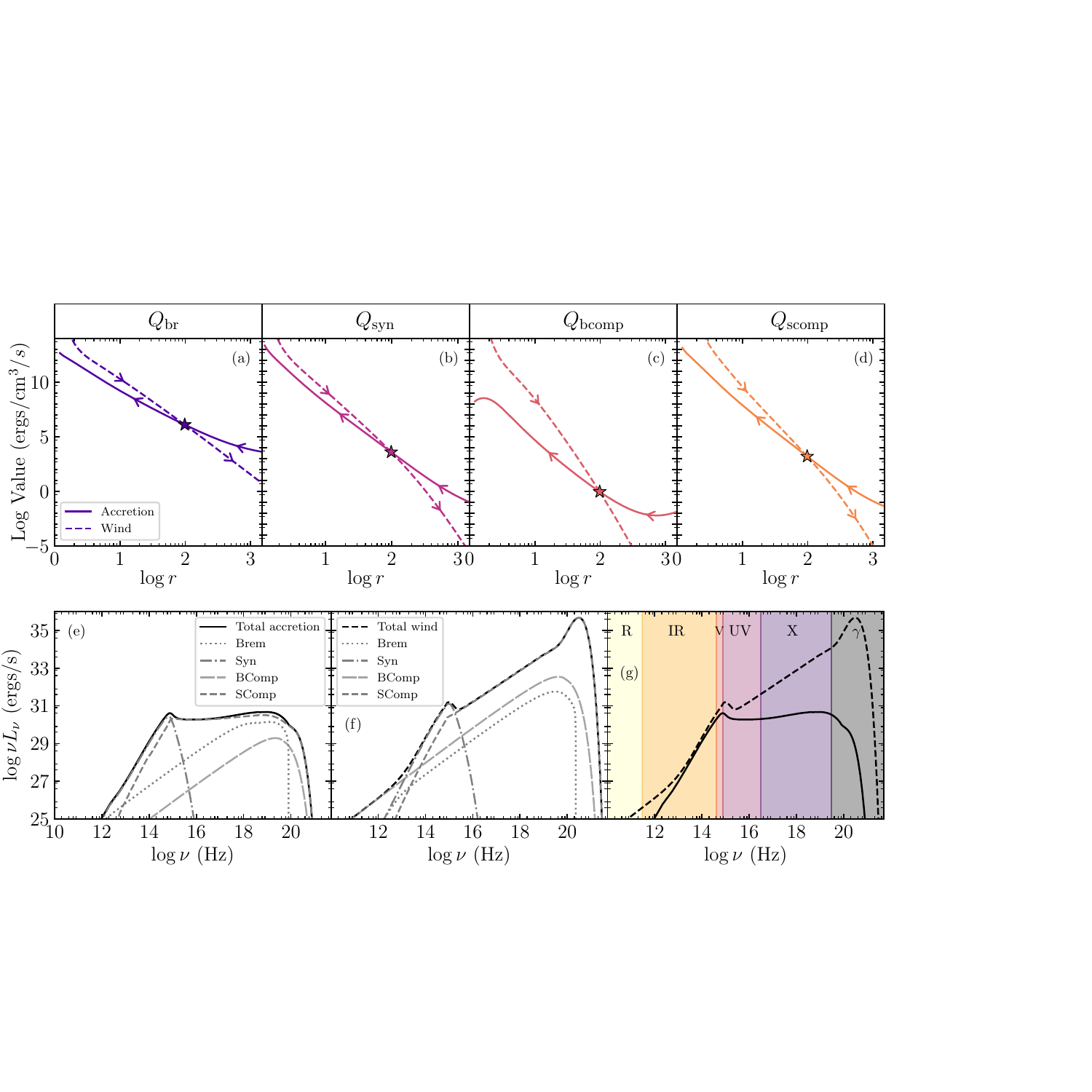}
   \caption{Emissivities (panels a--d) and spectra (panels e--g) for the solution plotted in Fig.~\ref{fig:sol}. In panels (a) -- (d), the solid curve is for the accretion flow and the dotted curve is for the wind flow. Spectra of different emission processes are marked in gray in panels (e) and (f). Shaded areas in panel (g) are the different regions of the electromagnetic spectrum. They are, from left to right: radio (R), infrared (IR), visible (V), ultraviolet (UV), X-ray (X) and gamma rays ($\gamma$).}
    \label{fig:em}
\end{figure}

The emissivities and spectra corresponding to the different radiative processes are shown in Fig.~\ref{fig:em}. Panels a--d present the bremsstrahlung emissivity ($\qbr$), synchrotron emissivity ($\qsy$), Comptonized bremsstrahlung emissivity ($\qcbr$), and Comptonized synchrotron emissivity ($\qcsy$), respectively, all in units of erg\,cm$^{-3}$\,s$^{-1}$.
For both the accretion and wind solutions, the dominant contribution to the emission arises from the innermost region of the flow, where the temperature and number density are comparatively high (see Fig.~\ref{fig:sol}c and e). Since the magnetic field strength is coupled to the gas pressure through the assumed equipartition prescription, $B$ also attains larger values in this region (Fig.~\ref{fig:sol}f). As a result, synchrotron and Comptonized synchrotron emission are enhanced close to the central object.
A comparison of the different cooling channels shows that bremsstrahlung emission dominates over most of the flow. However, very close to the central object, where the temperature, density, and magnetic field strength become large, the Comptonized synchrotron process is significantly enhanced and may contribute appreciably to the total radiative output.

\begin{table}
	\centering
    \small
	\caption{Distribution of the emitted luminosity across different regions of the electromagnetic spectrum}
	\label{tab:1}
	\begin{tabular}{lcc}
		\hline
		Electromagnetic & Accretion Spectra& Wind Spectra \\
		spectrum & (\% of total  & (\% of total \\

		& emission)  & emission) \\
		\hline\hline
		Radio (R) & $2.63\times 10^{-7}$ & $2.28\times 10^{-9}$  \\
		Infrared (IR) & 2.77 & $3.04\times 10^{-4}$  \\
		Visible (V) & 4.88 & $6.46\times 10^{-4}$  \\
		Ultraviolet (UV)& 20.94 &$8.77\times 10^{-3}$ \\
		X-ray (X)& 63.80 &2.32\\
		Gamma-ray ($\gamma$)&7.60&97.67\\
		\hline
	\end{tabular}
\end{table}

Figures~\ref{fig:em}(e) and (f) present the total spectra corresponding to the accretion (solid black curve) and wind (dashed black curve) solutions, respectively. The gray curves denote the contributions from the individual radiative processes: bremsstrahlung (Brem; dotted curve), synchrotron (Syn; dashed-dot curve), Comptonized bremsstrahlung (BComp; long-dashed curve), and Comptonized synchrotron (SComp; short-dashed curve), as indicated in the figure.
For the accretion solution (Fig.~\ref{fig:em}e), the overall spectral shape is predominantly governed by Comptonized synchrotron emission, which contributes approximately $73.14\%$ of the total luminosity. Bremsstrahlung is the second most important contributor, accounting for $17.06\%$ of the total emission, while synchrotron and Comptonized bremsstrahlung contribute $8.18\%$ and $1.62\%$, respectively.
The relatively small contribution from Comptonized bremsstrahlung can be understood from the intrinsic nature of the bremsstrahlung spectrum. Bremsstrahlung photons are produced at comparatively high energies, with the emission peaking in the hard X-ray to $\gamma$-ray regime (dotted gray curve). Consequently, the population of low-energy seed photons available for inverse Compton scattering is limited, reducing the efficiency of further energy amplification through Comptonization. As a result, the Comptonized bremsstrahlung component contributes only marginally to the total spectrum.
Although Fig.~\ref{fig:em}a--d shows that Comptonized synchrotron emission is not the dominant cooling mechanism throughout most of the flow, except in the immediate vicinity of the central object, Fig.~\ref{fig:em}e demonstrates that it largely determines the high-energy spectral shape. This indicates that the observable spectrum is predominantly produced in the innermost regions of the flow, where the temperature, density, and magnetic field strength attain their highest values. A more detailed analysis of the contributions from different radial zones to the total spectrum is presented in Section~\ref{sec:regions}.

The wind spectrum (Fig.~\ref{fig:em}f) differs significantly from the accretion spectrum in three important respects. First, the total luminosity of the wind is substantially larger. The bolometric luminosity of the accretion flow is $\lacc=3.63\times10^{31}$ erg/s, whereas the wind solution yields $\lwind=6.11\times10^{35}$ erg/s, nearly four orders of magnitude higher. This enhanced luminosity originates from the inner regions of the wind branch, where both the temperature and number density are significantly larger than those of the corresponding accretion solution prior to crossing the sonic point. Second, the wind spectrum is considerably harder than the accretion spectrum. The high-energy emission is overwhelmingly dominated by Comptonized synchrotron radiation, which contributes approximately $99.80\%$ of the total luminosity. The combination of high temperatures, strong magnetic fields, and efficient inverse-Compton scattering in the inner regions of the wind substantially boosts the high-energy photon population.
Third, unlike the accretion spectrum, the wind spectrum exhibits a distinct radio tail. This low-frequency component is primarily produced by bremsstrahlung emission originating from the outer regions of the wind.

Fig.~\ref{fig:em}g compares the observable spectra for both accretion and wind flows (black curves in panels e and f, respectively). Wind flows, as discussed above, are more luminous and harder than accretion flows for the same set of CoM.
In this figure, the different regions of the electromagnetic spectrum are highlighted using distinct shaded bands. From left to right, these correspond to the radio (R), infrared (IR), visible (V), ultraviolet (UV), X-ray (X), and gamma-ray ($\gamma$) bands. Both the accretion and wind solutions exhibit a synchrotron turnover frequency in the visible region.
The fractional contribution of the emitted luminosity in the various electromagnetic bands is summarized in Table~\ref{tab:1}. A clear distinction is observed between the accretion and wind spectra. The wind solution radiates predominantly in the $\gamma$-ray band, reflecting the strong contribution of Comptonized synchrotron emission and the comparatively higher temperatures attained in the inner regions of the flow. In contrast, the accretion spectrum is dominated by UV and X-ray emission, with only a modest contribution from the $\gamma$-ray regime. These spectral characteristics are broadly consistent with previous theoretical studies and observational evidence of black-hole winds \citep{ramzan23,ufo_fermi,king15}, as well as accretion flows around black holes \citep[and references therein]{kam25,zam01}. A common feature of both the accretion and wind spectra is the relatively small fraction of luminosity emitted in the radio and infrared bands.

\subsection{Contribution of different regions of the flow to the total spectra}
\label{sec:regions}
\begin{figure}
	\centering
    \includegraphics[width=1\columnwidth,  trim={1.cm 3.cm 8.6cm 7.4cm},clip]{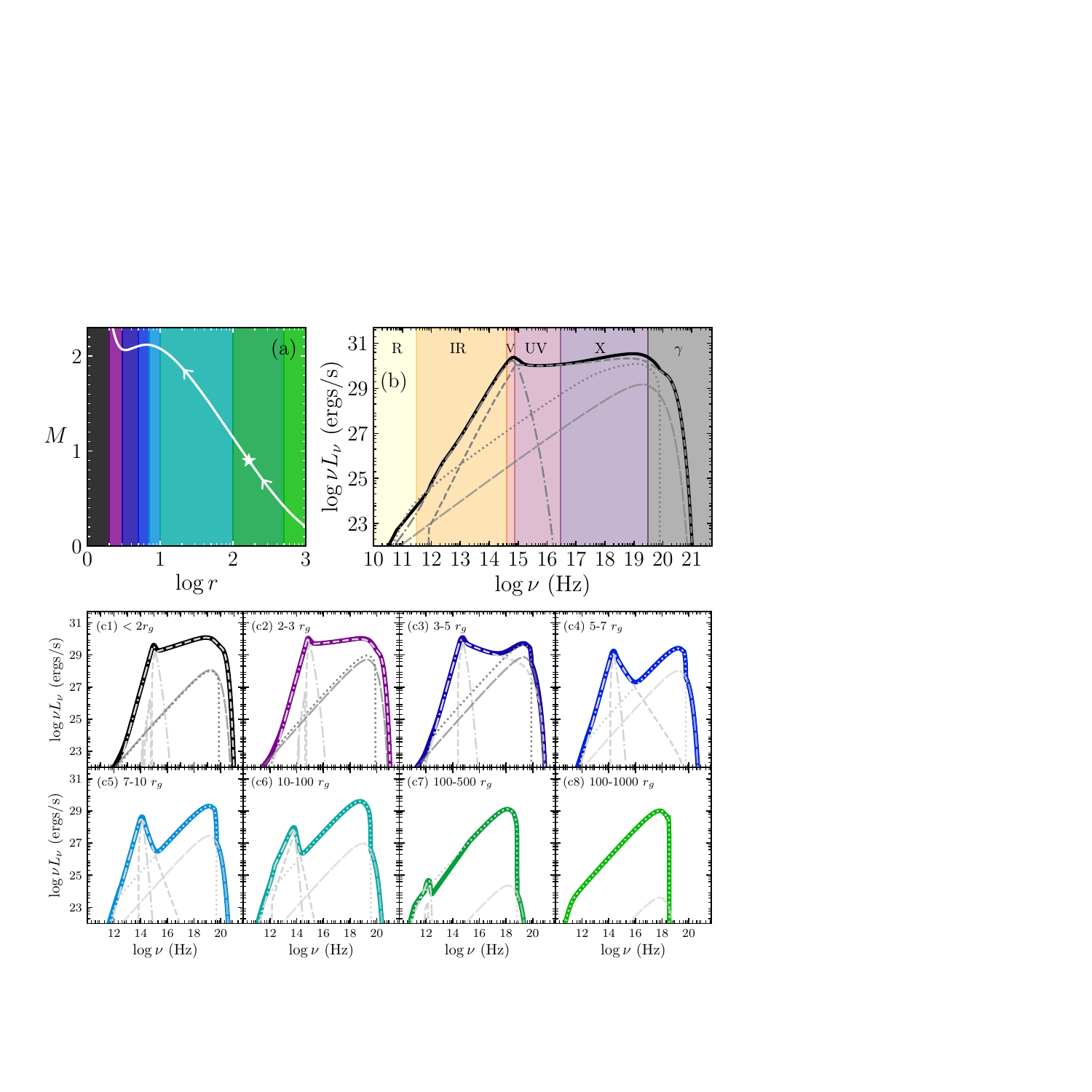}
    \caption{Contribution of different radial zones of the accretion flow to the total observed spectrum. Panel (a) plots the solution (white solid) divided into different colored regions; panel (b) shows the total spectrum (black solid) and the contributions of different emission processes marked in gray; and panel (c) shows the spectra originating from the different regions shaded in panel (a). The flow parameters are: $E=1.0005,~\lambda_0=1.5,~\alpha=0.01,~\beta=0.1$, $\mdot=0.1\medd$, $\mbh=10\msolar$, $\xi=1.0$. }
    \label{fig:radacc}
\end{figure}

\begin{figure}[h!!!!!!!]
	\centering
    \includegraphics[width=1\columnwidth,  trim={1.cm 3.cm 8.6cm 7.4cm},clip]{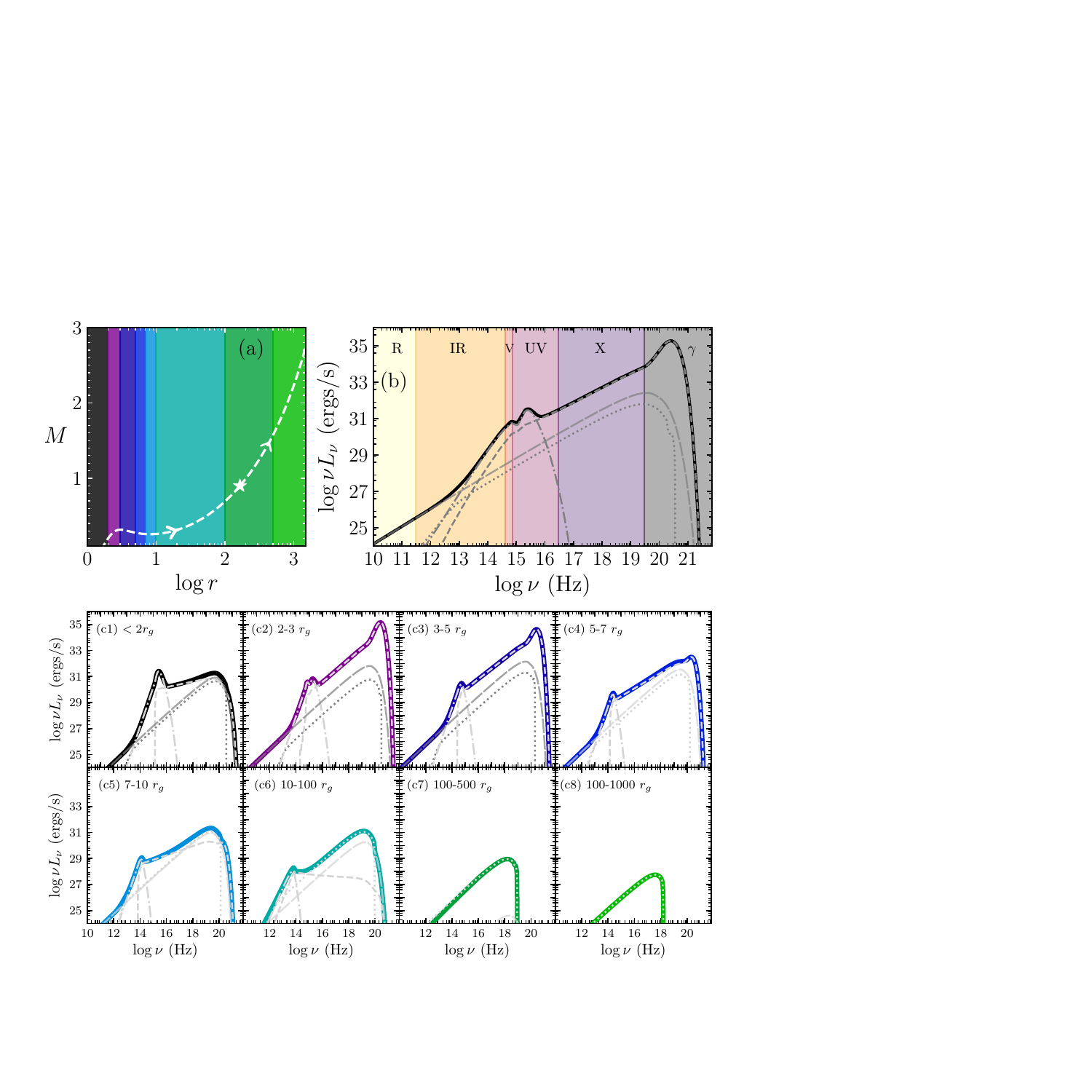}
   \caption{
   Contribution of different radial zones of the wind flow to the total observed spectrum for the same set of flow parameters as in Fig.~\ref{fig:radacc}. The descriptions of panels (a), (b), and (c) are identical to those in Fig.~\ref{fig:radacc}.}
    \label{fig:radwind}
\end{figure}
\begin{figure*}[h!!!!!!!]
\centering
	\includegraphics[width=1.9\columnwidth,  trim={0.cm 11.5cm 0.cm 8.2cm},clip]{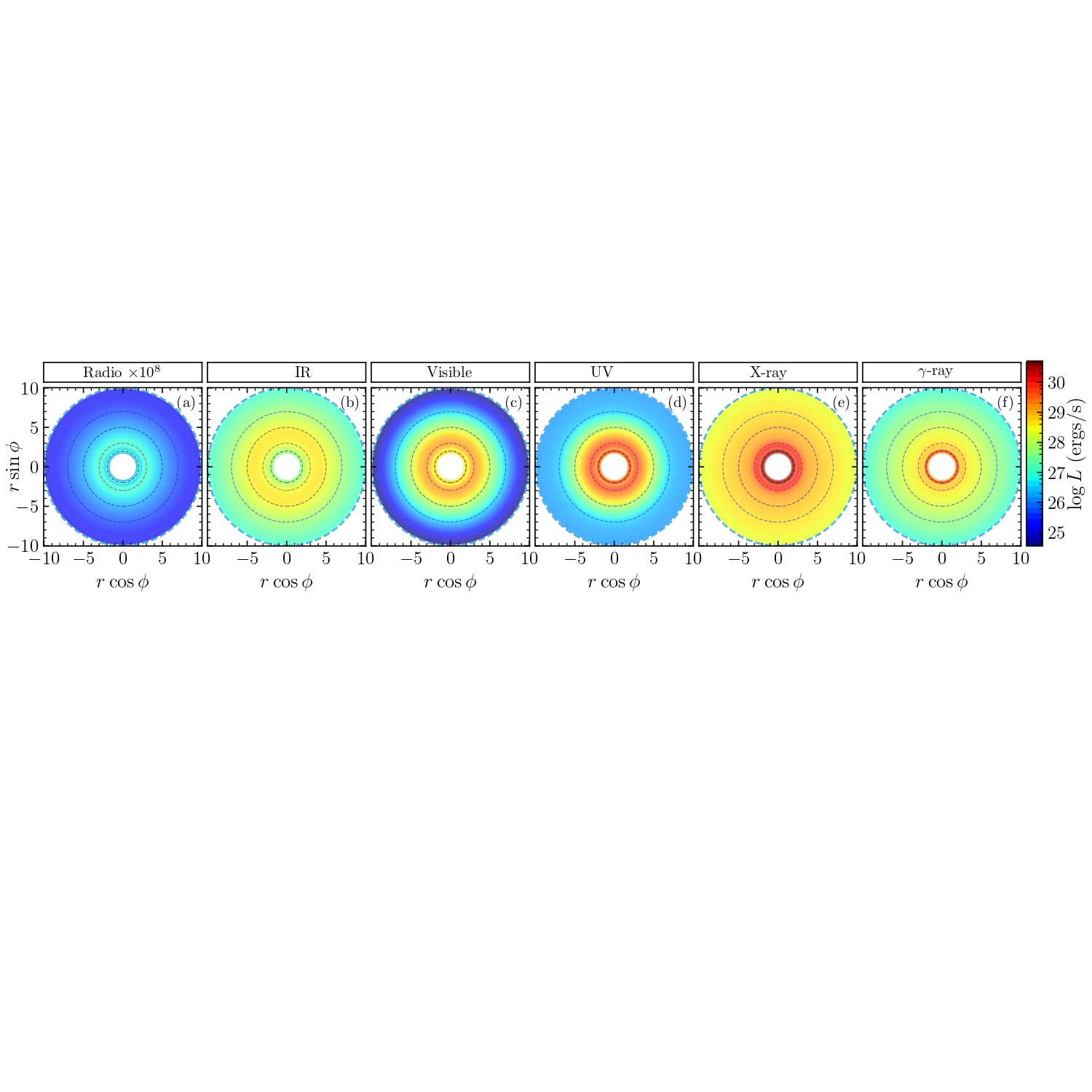}
    \caption{Accretion-flow images in different electromagnetic wavebands, with the luminosity represented by the color scale. The flow parameters are the same as those adopted in Fig.~\ref{fig:radacc}.}
    \label{fig:imageem}
\end{figure*}

As discussed in the preceding sections, the observed spectra are dominated by emission from the innermost regions of the flow. In this section, we investigate in detail the relative contributions of different radial zones of the accretion/wind flows to the emergent spectra. For this purpose, we adopt the  flow parameters: $E=1.0005,~\lambda_0=1.5,~\alpha=0.01,~\beta=0.1$, $\mdot=0.1\medd$, $\mbh=10\msolar$, $\xi=1.0$.
The accretion and corresponding wind solutions are presented in Figs.~\ref{fig:radacc} and \ref{fig:radwind}, respectively. In both figures, the global transonic solution is shown in panel (a) by the white curve. For the chosen set of flow parameters, both the accretion and wind branches pass through a single outer sonic point ($\rco$), indicated by the white star.
The resulting spectra are displayed in panel (b) of each figure. Individual radiative components—bremsstrahlung (dotted curve), synchrotron (dashed-dot curve), Comptonized synchrotron (short-dashed curve), and Comptonized bremsstrahlung (long-dashed curve)—are shown in gray. Different regions of the electromagnetic spectrum are highlighted by shaded bands. To examine the radial dependence of the emission, the flow shown in panel (a) is divided into eight radial zones: (1) $<2\rg$, (2) $2-3\rg$, (3) $3-5\rg$, (4) $5-7\rg$, (5) $7-10\rg$, (6) $10-100\rg$, (7) $100-500\rg$ and (8) $500-1000\rg$. These regions are distinguished by different colors. The spectral contribution from each radial zone is shown in panels c1--c8 as solid colored curves, with the color scheme corresponding to the respective regions marked in panel (a). The individual radiative components are plotted in gray inside all the panels, using the same line style as in panel (b).
The fractional contribution from the different radial zones is summarized in the fourth and fifth columns of Table~\ref{tab:2} for the accretion and wind solutions, respectively. A detailed discussion of these contributions is presented below.

\subsubsection{Accretion flows}
\label{sec:radacc}
\setlength{\tabcolsep}{2pt}
\begin{table}
	\centering
    \small
	\caption{Emission from different regions of the flow}
	\label{tab:2}
	\begin{tabular}{cccccc}
		\hline
		Panel &Radius & Color code & Accretion flow &Wind flow \\
		No.&in $\rg$&& \% of $\lacc$ & \% of $\lwind$\\
		\hline\hline
		c1&<2 & Black & 31.60 & 0.04\\
		c2&2-3 & Violet & 39.41 & 75.86\\
		c3&3-5 & Indigo & $18.18$& 22.89 \\
		c4&5-7& Blue & $4.23$& 0.34\\
		c5&7-10& Light blue &$2.63$& 0.03\\
		c6&10-100& Sea green &$5.33$& 0.02\\
		c7&100-500& Green&$1.65$& 1.10$\times 10^{-4}$\\
		c8&500-1000& Light green&$1.28$& 2.77$\times 10^{-10}$\\
		\hline
	\end{tabular}
\end{table}
The bolometric luminosity of the accretion flow is $\lacc=2.36\times 10^{31}$ergs/s, with more than $95\%$ of the total luminosity originating from the innermost region, $r\lesssim 10\rg$ (see the fourth column of Table~\ref{tab:2}). Panels c1--c8 of Fig.~\ref{fig:radacc} demonstrate a progressive decline in the emitted radiation with increasing distance from the central object. This behavior is primarily driven by the decrease in both the number density and temperature of the flow at larger radii. Nevertheless, a few outer regions exhibit a slightly higher contribution than their neighboring inner regions, e.g., $L_{10-100\rg} >L_{7-10\rg}$ (see Table~\ref{tab:2}, fourth column). This apparent anomaly arises from the unequal radial extents of the zones considered. While panel c5 represents emission integrated over the relatively narrow region $7-10\rg$, panel c6 corresponds to the much broader radial range $10-100\rg$. The larger volume encompassed by the latter region compensates for its lower emissivity, resulting in a modest increase in its total contribution to the observed luminosity.

An interesting feature emerges in the innermost region of the flow. Despite the fact that the temperature, number density, and magnetic field strength attain their highest values within $r<2\rg$, the observed luminosity from this region is lower than that from the neighboring zone, i.e., $L_{<2\rg}<L_{2-3\rg}$ (see panels c1 and c2 of Fig.~\ref{fig:radacc}). This behavior can be attributed to the strong gravitational field of the central object. Photons produced in the inner regions experience significant gravitational redshift and light bending, and a substantial fraction are trapped rather than escaping to infinity. Consequently, the radiation reaching the observer from the innermost region is reduced despite the locally enhanced emissivity.

A comparison between the spectra originating from the inner regions (Fig.~\ref{fig:radacc} c1--c3) and those from the outer regions (Fig.~\ref{fig:radacc} c7 and c8) reveals that the innermost parts of the flow are responsible for the bulk of the luminosity and largely determine the high-energy spectral shape. In contrast, the outer regions contribute predominantly at lower frequencies. The panels also highlight the radial dependence of the dominant emission mechanisms. The spectra from the inner zones are primarily governed by Comptonized synchrotron emission, producing a hard power-law component that extends to high energies. At larger radii, however, the temperature, density, and magnetic field strength decrease substantially, suppressing synchrotron production and Comptonization. As a result, bremsstrahlung becomes the dominant radiative process in the outer regions (cf. Fig.~\ref{fig:em}). Panels c4 and c5 of Fig.~\ref{fig:radacc} illustrate the gradual transition between these two regimes.
The total observed spectrum is shown in Fig.~\ref{fig:radacc}b. The spectral energy distribution is dominated by X-ray emission, which contributes approximately $67.77\%$ of the total radiative output. This dominance arises primarily from the strong Comptonized synchrotron component produced in the hot inner regions of the accretion flow.

Figure~\ref{fig:imageem} presents face-on ($\theta_i=0^\circ$) images of the accretion flow in different bands of the electromagnetic spectrum. The images are restricted to the innermost region of the flow, $r<10\rg$, where the majority of the observable emission is produced, as has been demonstrated in the previous analysis. The color scale in each panel represents the emitted luminosity, while the dashed circles mark radii of $2\rg$, $3\rg$, $5\rg$, $7\rg$, and $10\rg$. These radii correspond to the zones whose spectral contributions were analyzed in Fig.~\ref{fig:radacc}.
A common feature across all wavebands is that the emission is concentrated toward the central regions of the flow, with the luminosity decreasing outward. This behavior reflects the radial profiles of temperature, density, and magnetic field strength, all of which attain their highest values close to the black hole. Consequently, the inner regions appear brighter (redder) than the outer regions (bluer) in all panels.

The radio emission (Fig.~\ref{fig:imageem}a) is extremely weak throughout the entire flow, consistent with the small contribution of the radio band to the total spectral energy distribution. In contrast, the infrared emission (Fig.~\ref{fig:imageem}b) exhibits relatively little spatial variation within the region shown. The most prominent emission is observed in the X-ray band (Fig.~\ref{fig:imageem}e), indicating that the system is intrinsically X-ray bright. This is consistent with the spectral energy distribution presented in Fig.~\ref{fig:radacc}b, where the dominant contribution to the total luminosity arises from X-ray photons.
The images demonstrate that photons of different energies originate preferentially from different regions of the flow.  In the innermost region, $2\rg < r < 3\rg$, the emission is dominated by X-rays and is accompanied by a significant contribution from $\gamma$-rays. At intermediate radii, $3\rg < r < 7\rg$, the contribution from high-energy photons gradually decreases, while the visible and ultraviolet bands become increasingly important in addition to the persistent X-ray emission. This trend reflects the progressive decline in temperature and the reduced efficiency of Comptonization with increasing distance from the central object.

\subsubsection{Wind flows}
\label{sec:radwind}

Figure~\ref{fig:radwind} presents an analysis of the wind solution similar to that presented for the accretion flow in Fig.~\ref{fig:radacc}. The marked regions and line styles remain unchanged. The wind spectrum is considerably harder than the accretion spectrum, with the spectral energy distribution peaking in the $\gamma$-ray regime, whereas the accretion spectrum peaks primarily in X-rays. The innermost region ($r<2\rg$)  constitutes an exception to this. In this zone, the spectrum is dominated by synchrotron emission, causing the peak luminosity to occur in the visible--UV band (see Figure~\ref{fig:radwind}c1).

Comptonized synchrotron radiation is the primary cooling mechanism in the wind solution, contributing approximately $99.80\%$ of the total emissivity. As a result, nearly all radial zones are characterized by spectra dominated by hard X-ray and $\gamma$-ray photons. The wind is also substantially more luminous than the accretion flow, with a bolometric luminosity of $\lwind=2.47\times10^{35}$erg/s. The approximately four orders of magnitude increase in luminosity, compared to accretion flows, arises from the combination of higher temperatures and lower radial velocities in the wind. The elevated temperatures increase the production of synchrotron seed photons and enhance the efficiency of inverse-Compton scattering, while the lower radial velocities increase the residence time of the plasma within the emitting region, allowing the gas to radiate more efficiently before escaping. Together, these effects produce a luminosity that is several orders of magnitude larger than that of the corresponding accretion solution.

According to the fifth column of Table~\ref{tab:2}, the observed radiation from the wind solution originates predominantly from the innermost regions of the flow. More specifically, over $98\%$ of the total luminosity is emitted from the region $2\rg<r<5\rg$. Despite the high temperatures and densities attained very close to the central object, the contribution from the region $r<2\rg$ is negligible. In addition to photon trapping by the strong gravitational field, the flow in this region is characterized by large optical depths, resulting in long photon escape timescales \citep{mineshige2000,ohsuga02,xie12}. Consequently, only a small fraction of the locally produced radiation is able to escape and reach a distant observer. In contrast, the region $2\rg<r<3\rg$ alone contributes nearly $75\%$ of the total observed luminosity.
A flat radio tail, similar to that seen in Fig.~\ref{fig:em}f, is present in the wind spectrum and originates primarily from the innermost regions of the flow (see panels c1--c4). This behavior differs markedly from that of the accretion solution, where the radio emission arises predominantly from the outermost regions.
Another noteworthy feature is the presence of a double-peaked synchrotron component. This signature originates in the innermost regions, particularly within $2\rg<r<3\rg$ (see panel c2 of Fig.~\ref{fig:radwind}). A comparison with the wind spectrum shown in Fig.~\ref{fig:em}f, where no such feature is present, suggests that one of the synchrotron peaks is suppressed by optical-depth effects. In the present case, the lower optical depth of the inner flow allows both peaks to be visible to a distant observer. A more detailed discussion of this feature is provided in Appendix~\ref{app:winddh}.

\begin{figure}[h!!!!]
    \centering

    \includegraphics[width=1.0\columnwidth,  trim={0.3cm 6.5cm 9.8cm 7.4cm},clip]{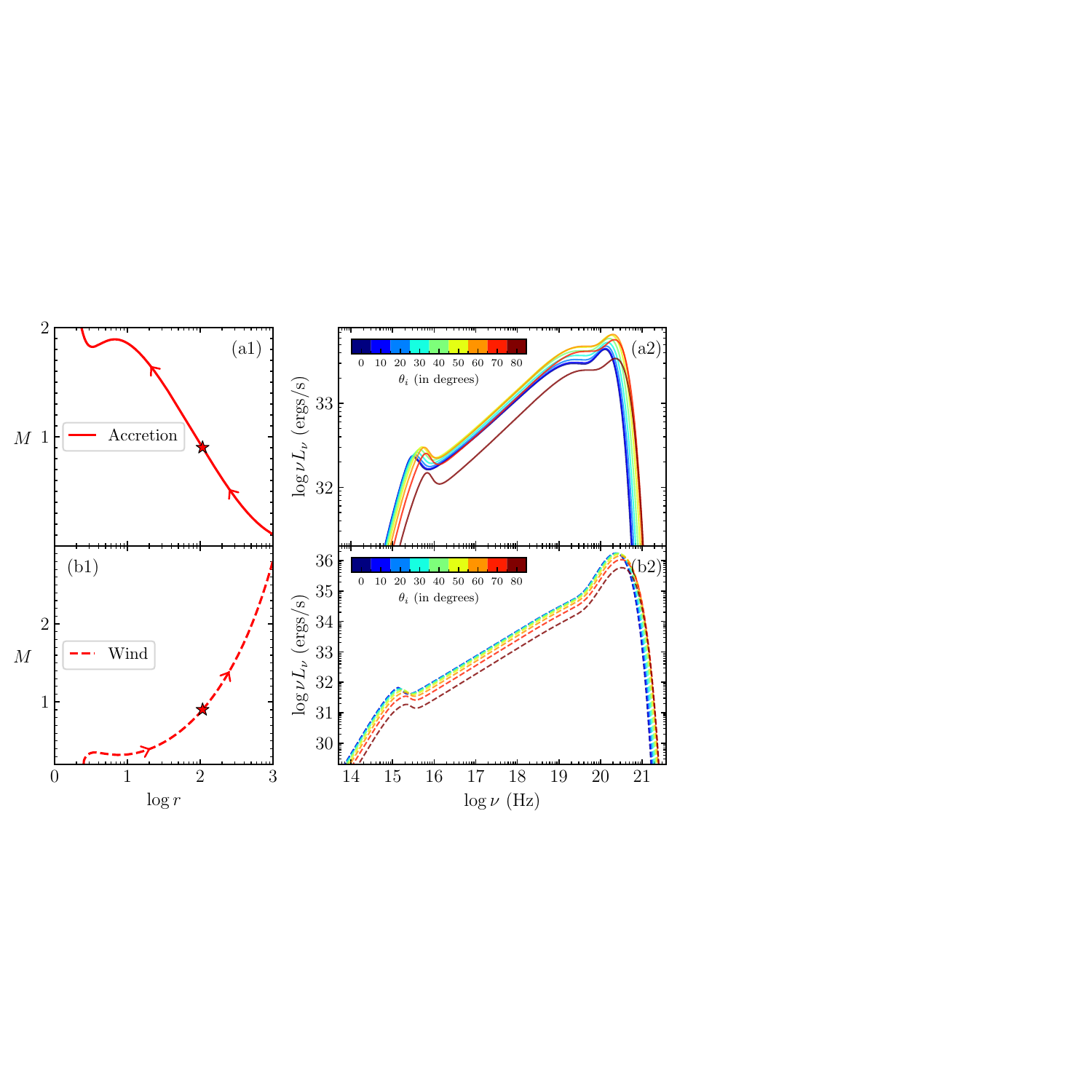}
   \caption{Left panels (a1) and (b1): Typical global transonic solutions for accretion (solid curves) and wind (dashed curves). The outer sonic point is marked using a star. The direction of flow is given by arrows. Right panels (a2) and (b2): Spectra as observed at different inclination angles ($\thetai$). The flow parameters used are: $E=1.0005,~\lambda_0=1.5,~\alpha=0.01,~\beta=0.8$, $\mdot=0.2\medd$, $\mbh=10\msolar$, $\xi=1.0$.}
    \label{fig:angle}
\end{figure}

\subsection{Spectra as viewed from different inclination angles}

This section examines the spectra of accretion and wind solutions as viewed by observers at different inclination angles. The flow parameters are $E=1.0005$, $\lambda_0=1.5$, $\alpha=0.01$, $\beta=0.8$, $\mdot=0.2\medd$, $\mbh=10\msolar$, and $\xi=1.0$. For this set of parameters, both the accretion and wind branches pass through a single sonic point, marked by a red star in panels (a1) and (b1) of Fig.~\ref{fig:angle}. The inclination angle, $\theta_i$, is varied from $0^\circ$ to $80^\circ$ in steps of $10^\circ$, where $\theta_i=0^\circ$ corresponds to a face-on view. For both accretion and wind solutions, increasing the inclination angle shifts the spectra toward higher energies, resulting in a relative suppression of the low-energy flux and an enhancement of the high-energy component. Similar behavior has been reported in previous studies of relativistic accretion flows \citep{arka17}.

For the accretion solution, the low-energy part of the spectrum originates primarily from the outer regions of the flow (see Section~\ref{sec:radacc}), where relativistic effects are relatively weak and geometrical projection effects dominate. Since the projected area of the emitting surface decreases as $\cos\theta_i$, the low-energy flux progressively diminishes with increasing inclination angle. In contrast, the high-energy radiation is produced in the innermost regions of the flow, where relativistic Doppler boosting and gravitational effects become significant. These effects shift photons to higher observed energies, resulting in a harder spectrum at larger inclination angles. Similar behavior has been discussed by \cite{li2005}.
An interesting feature is that the bolometric luminosity, and consequently the radiative efficiency, increase with inclination angle only up to $\theta_i\approx60^\circ$. Beyond this value, both quantities begin to decrease. The corresponding efficiencies, defined as $\etar=(\lbol/\mdot c^2)\times100\%$, for increasing values of $\theta_i$ are $6.63\times10^{-3}$, $6.82\times10^{-3}$, $7.36\times10^{-3}$, $8.23\times10^{-3}$, $9.30\times10^{-3}$, $1.02\times10^{-2}$, $1.05\times10^{-2}$, $9.05\times10^{-3}$, and $5.4\times10^{-3}$. A similar trend was reported by \cite{ppbiswas25}, who performed detailed ray-tracing calculations using the GYOTO code \citep{vincent11}. They argued that, for observers located close to the equatorial plane, only a relatively small fraction of photons emitted by the disk reach the observer.
This behavior differs from the results of \cite{jk97}, who reported a monotonic increase in the observed emission with inclination angle. A likely reason for this discrepancy is the inclusion of electron-scattering limb darkening in the present work. The limb-darkening factor contains an explicit $\cos\theta_i$ dependence \citep{c75,li2005}, which becomes increasingly important at large inclination angles and eventually outweighs the enhancement due to relativistic beaming, leading to a reduction in the observed luminosity.

The wind spectra shown in Fig.~\ref{fig:angle}b2 also shift toward higher frequencies with increasing inclination angle, owing to the combined effects of Doppler and gravitational frequency shifts. However, unlike the accretion solution, the bolometric luminosity and radiative efficiency decrease monotonically with increasing $\theta_i$. As discussed in Section~\ref{sec:radwind}, the wind is characterized by a relatively high optical depth, which suppresses the escaping radiation. Consequently, the observed wind spectrum is influenced more strongly by optical-depth and limb-darkening effects than by relativistic boosting. The reduction in projected area together with the limb-darkening correction therefore leads to a gradual decrease in the observed luminosity as the observer approaches the equatorial plane.

\subsection{Distinct signature of shocked accretion and wind flows}
\label{sec:shockresults}

\begin{figure}[h!!!!!!]
	\includegraphics[width=1.\columnwidth,  trim={0.3cm 5.cm .cm 8.cm},clip]{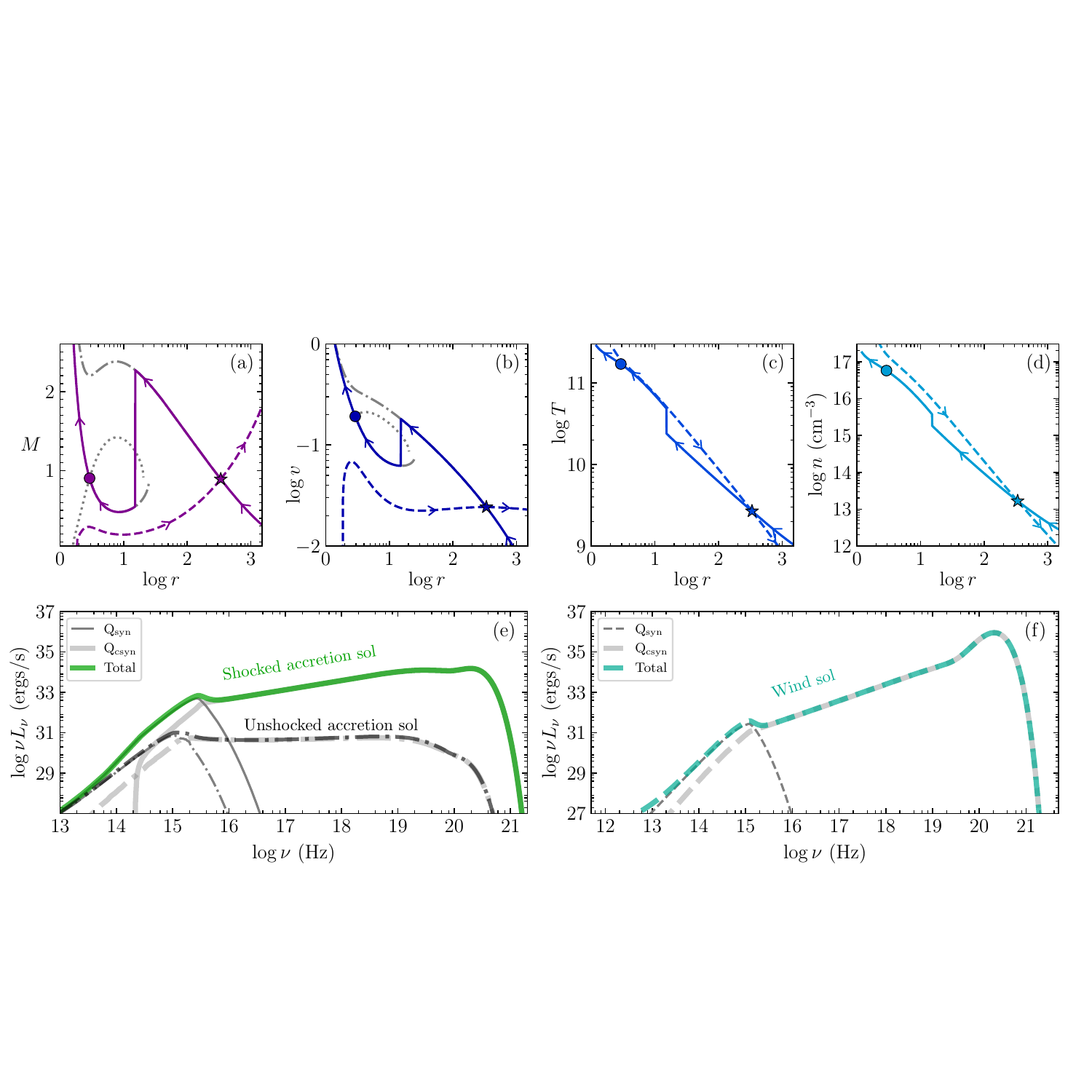}
   \caption{The upper panels show the transonic accretion (solid) and wind (dashed) solutions along with the corresponding flow variables.
   The lower panels present the spectra: panel (e) compares the shocked (solid green) and unshocked (dashed-dot black) accretion solutions, while panel (f) shows the wind spectrum (cyan dashed). The synchrotron and Comptonized synchrotron components are plotted in dark and light gray, respectively. The corresponding line styles for shocked and unshocked solutions have been used. The flow parameters are $E=1.0001$, $\lambda_0=1.55$, $\alpha=0.01$, $\beta=0.5$, $\mdot=0.1\medd$, $\mbh=10\msolar$, and $\xi=1.0$.}
    \label{fig:shockacc}
\end{figure}

\begin{figure}[h!!!!!!]
	\includegraphics[width=1.\columnwidth,  trim={0.3cm 5.cm .cm 8.cm},clip]{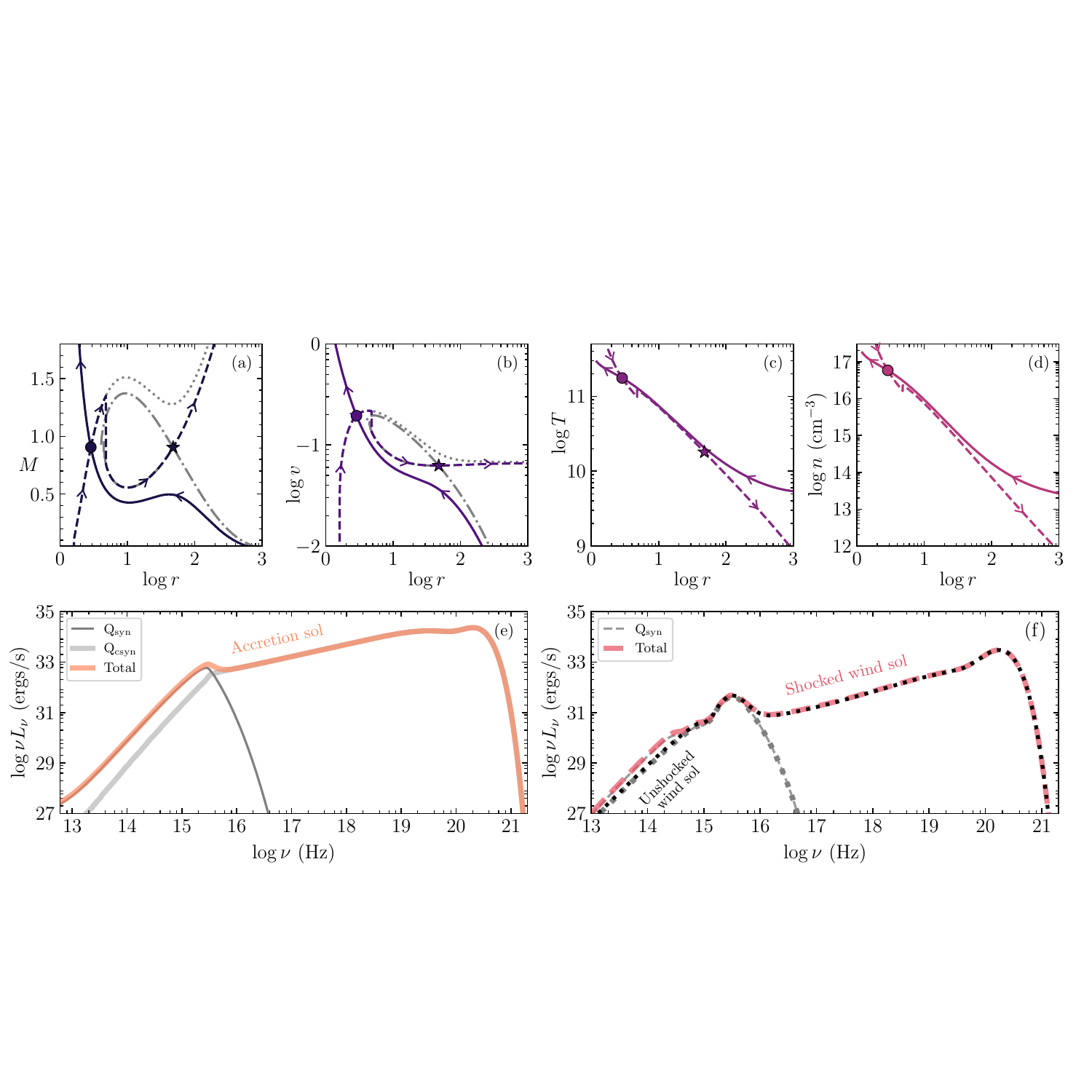}
    \caption{Same as Fig.~\ref{fig:shockacc}, except that the wind solution undergoes a shock transition. The Bernoulli parameter is $E=1.002$, while all other flow parameters remain unchanged. In panel (f), the shocked and unshocked wind spectra are shown by the dashed red and dotted black curves, respectively.}
    \label{fig:shockwind}
\end{figure}
\begin{figure*}[h!!!!!]
	\centering
    \includegraphics[width=1.8\columnwidth,  trim={0.cm 8.5cm 0.cm 3.5cm},clip]{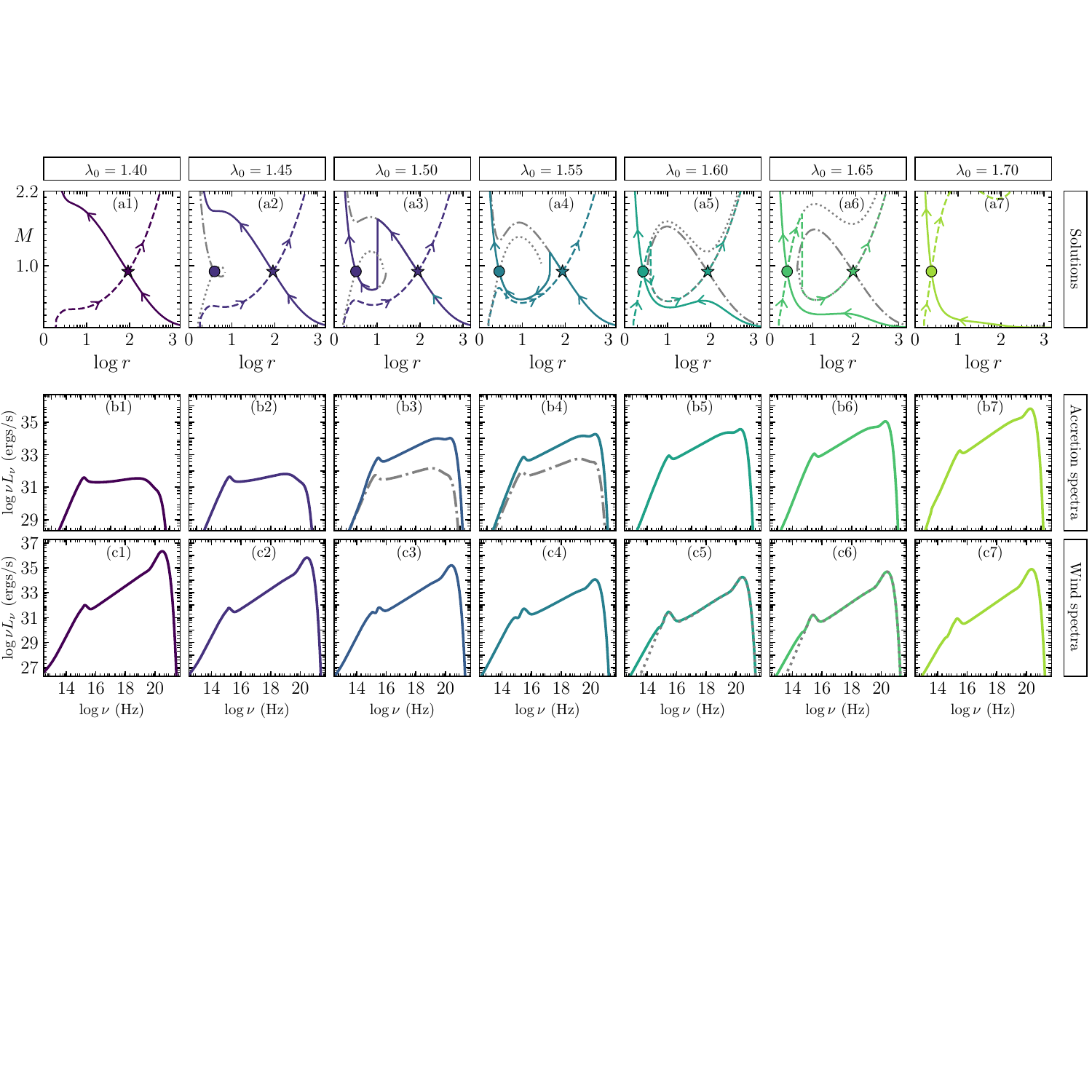}
    \caption{Top panels: Global transonic accretion (solid colored curves) and wind (dashed colored curves) solutions for different values of angular momentum.
    Middle and bottom panels show the corresponding accretion and wind spectra.
    The colored curves represent the shocked solutions, while the gray curves (in some panels) show the spectra of the corresponding shock-free solutions.
    The remaining flow parameters are $E=1.001$, $\alpha=0.01$, $\beta=0.5$, $\mdot=0.1\medd$, $\mbh=10\msolar$, and $\xi=1.0$.}

    \label{fig:angmomvar}
\end{figure*}
This section examines the spectral signatures of shocks in accretion and wind flows. The flow parameters are fixed at $\lambda_0=1.55$, $\alpha=0.01$, $\beta=0.5$, $\mdot=0.1\medd$, $\mbh=10\msolar$, and $\xi=1.0$. To obtain an accretion shock, we set $E=1.0001$, whereas a shocked wind solution is obtained for $E=1.002$.
Figure~\ref{fig:shockacc} presents the results for the accretion shock, while Fig.~\ref{fig:shockwind} shows the corresponding wind solution. We first discuss the accretion case. For $E=1.0001$, the accretion flow undergoes a shock transition at $\rsh=15.21\rg$ (Fig.~\ref{fig:shockacc}a, solid curve). The supersonic branch passing through the outer sonic point, $\rco$, encounters the shock and subsequently jumps to the subsonic branch. The flow then passes through the inner sonic point, $\rci$, and reaches the central object supersonically. The arrows indicate the direction of matter flow. For the same set of parameters, the wind solution remains shock-free and passes through a single sonic point at $\rco$.
The shock transition is also reflected in the other flow variables. Panels (b), (c), and (d) show the radial velocity, temperature, and number density, respectively. Across the shock, the velocity decreases abruptly, while the temperature and density increase substantially owing to the conversion of bulk kinetic energy into thermal energy. The enhanced post-shock temperature and density significantly increase the local emissivity, leading to a much brighter spectrum than that of the corresponding shock-free solution. This effect is evident in Fig.~\ref{fig:shockacc}e, where the bolometric luminosity of the shocked accretion flow (solid green curve) exceeds that of the unshocked solution (dashed-dot black curve) by nearly three orders of magnitude. Correspondingly, the radiative efficiency, $\etar$, increases from $4.90\times10^{-5}\%$ to $5.98\times10^{-2}\%$. The shocked spectrum is also harder, exhibiting a stronger high-energy component and a steeper power-law tail. To identify the origin of this enhancement, the synchrotron (thin dark-gray) and Comptonized synchrotron (thick light-gray) components are shown using the corresponding line styles. The higher post-shock temperature and density strengthen the synchrotron emission and shift its turnover frequency to higher energies. Consequently, a larger population of energetic synchrotron photons becomes available for inverse-Compton scattering, leading to a substantial enhancement of the Comptonized synchrotron component. This component dominates the high-energy part of the spectrum and peaks in the $\gamma$-ray regime.

Figure~\ref{fig:shockwind}a shows a wind solution containing a shock transition located at $\rsh=4.79\rg$ (dashed violet curve). The Bernoulli parameter is $E=1.002$, while all other flow parameters are identical to those used in the previous case. Wind shocks are analogous to accretion shocks, except that the direction of flow is reversed. The outflow is launched from the vicinity of the central object and propagates outward through a shock transition before reaching large distances. For the same set of parameters, the accretion branch remains shock-free and passes smoothly through the inner sonic point, $\rci$ (solid curves). The shock signatures are also evident in the radial profiles of velocity, temperature, and number density shown in panels (b)--(d) (dashed curves). As the outflow encounters the shock, part of its bulk kinetic energy is converted into thermal energy, resulting in a decrease in velocity and a corresponding increase in both temperature and density across the shock front. In panel (f), the spectra of the shocked (red dashed) and unshocked (black dotted) wind solutions are compared. The corresponding synchrotron components are shown by the thin dark-gray curves. Unlike the accretion case, the presence of a shock produces only a marginal change in the overall wind spectrum. This behavior can be attributed to two factors. First, as discussed in Section~\ref{sec:radwind}, the majority of the observed luminosity originates from the region $r\lesssim5\rg$. Since the shock is located near the outer boundary of this dominant emitting region, its influence on the total luminosity remains limited. Second, the wind shock is comparatively weak. The shock strength, defined as the ratio of the pre-shock to post-shock Mach numbers, is only 1.78, whereas the corresponding accretion shock has a strength of 4.13. Consequently, the post-shock enhancement in temperature and density is modest, leading to only a negligible change in the bolometric luminosity. The most noticeable spectral signature of the wind shock appears at low frequencies, where the radio tail is enhanced due to increased synchrotron emission. This behavior contrasts with the accretion shock, which primarily modifies the high-energy portion of the spectrum while leaving the radio emission largely unaffected.

\subsection{Variation of angular momentum and the global topology of transonic solutions}
In this section, we investigate the effect of angular momentum on the global topology of accretion and wind solutions. The flow parameters are fixed at $E=1.001$, $\alpha=0.01$, $\beta=0.5$, $\mdot=0.1\medd$, $\mbh=10\msolar$, and $\xi=1.0$. Figures~\ref{fig:angmomvar}a1--a7 show the transonic accretion (solid colored curves) and wind (dashed colored curves) solutions for $\lambda_0=1.40$, $1.45$, $1.50$, $1.55$, $1.60$, $1.65$, and $1.70$. The outer and inner sonic points, $\rco$ and $\rci$, are denoted by stars and filled circles, respectively. The gray curves represent either non-global branches that do not connect the horizon to infinity or unphysical solutions because of their lower entropy.

For the lowest angular momentum considered, $\lambda_0=1.40$ (panel a1), both the accretion and wind solutions pass through a single outer sonic point. These solutions resemble Bondi-type flows, where gravity alone determines the transonic behavior and only one sonic point exists. As the angular momentum increases, the centrifugal force modifies the effective potential and gives rise to multiple sonic points (MSPs). Consequently, for $1.45\leq\lambda_0\leq1.65$, both $\rco$ and $\rci$ are present. However, the existence of MSPs does not necessarily imply that both sonic points are connected by global solutions. For example, at $\lambda_0=1.45$ (panel a2), the branches passing through $\rci$ are non-global, and the physical accretion and wind solutions continue to pass through $\rco$, similar to the $\lambda_0=1.40$ case. As the angular momentum is increased further, the centrifugal barrier becomes sufficiently strong to halt the incoming supersonic flow and trigger shock formation. Accordingly, the accretion solutions corresponding to $\lambda_0=1.50$ and $1.55$ (panels a3 and a4) harbor shocks at $\rsh=10.25\rg$ and $43.85\rg$, respectively. For $\lambda_0=1.60$ and $1.65$ (panels a5 and a6), the global accretion solution switches to the branch passing through $\rci$, while the branch passing through $\rco$ becomes non-global. Physically, larger angular momentum reduces the radial infall velocity and increases the residence time of the flow, allowing more efficient cooling. The resulting reduction in temperature modifies the sound-speed profile and shifts the location of the transonic transition. Since the sonic point is defined by the condition $v=\as$, the global solution favors the inner sonic point, where both the flow velocity and temperature remain sufficiently high to satisfy the sonic condition.

The wind solutions exhibit a qualitatively similar evolution with increasing angular momentum. At low $\lambda_0$, the global wind branch passes through a single $\rco$. For $\lambda_0=1.60$ and $1.65$, the wind solutions undergo shock transitions at $\rsh=4.01\rg$ and $5.61\rg$, respectively. These shocks are analogous to the accretion shocks discussed in Section~\ref{sec:shockresults}, except that the direction of the flow is reversed. Finally, for $\lambda_0=1.70$ (panel a7), both the accretion and wind solutions pass through a single inner sonic point, while the outer sonic point disappears altogether. In this regime, the centrifugal force dominates over gravity over a substantial radial range, preventing the formation of the outer sonic point and leaving $\rci$ as the only physically relevant transonic transition.

The corresponding accretion spectra are shown in the middle panels (Fig.~\ref{fig:angmomvar}b1--b7). A monotonic increase in the bolometric luminosity is observed with increasing angular momentum, with $\lbol$ rising by nearly four orders of magnitude across the range of $\lambda$ considered. This enhancement arises because larger angular momentum reduces the radial infall velocity and increases the rotational support of the flow, thereby increasing the residence time of the plasma in the emitting region. As a result, the matter has more time to radiate before reaching the central object. For the shocked solutions (panels b3 and b4), the bolometric luminosity increases by approximately $1.5$--$2$ orders of magnitude relative to the corresponding shock-free solutions (gray dashed-dot curves). This enhancement is caused by the increase in post-shock temperature and density, as discussed in Section~\ref{sec:shockresults}.

The wind spectra are presented in the bottom panels (Fig.~\ref{fig:angmomvar}c1--c7). In contrast to the accretion solutions, the luminosity decreases with increasing angular momentum. Since the flow direction is reversed, the influence of angular momentum on the thermodynamic properties of the gas is also reversed. Higher angular momentum promotes stronger cooling in the wind, leading to a reduction in temperature and, consequently, a lower radiative output. The double-humped synchrotron feature is again visible in some spectra (panels c3 and c4); its origin is discussed in Appendix~\ref{app:winddh}. Some wind solutions harbor shocks (panels c5 and c6). The gray dotted curves represent the spectra that would be obtained if the corresponding wind solutions did not undergo shock transitions. Unlike the accretion case, the presence of a shock produces only a negligible change in the bolometric luminosity. A similar conclusion was drawn in the previous section. However, the low-energy bandwidth is enhanced owing to the increase in synchrotron emission behind the shock. This behavior contrasts with accretion shocks, which primarily modify the high-energy component of the spectrum while leaving the low-energy emission largely unaffected.

\section{Conclusions}
\label{sec:conclusions}

In this work, we investigated the spectral properties of viscous transonic accretion and thermally driven wind solutions around compact objects. The hydrodynamic solutions were obtained using the Implicit--Explicit (ImEx) methodology developed by \cite{s25}, which enables the successful integration of the conservation equations in the presence of a realistic viscosity prescription and radiative processes. Owing to the strong coupling between the hydrodynamic variables and the dissipative source terms, these equations are inherently stiff. As a result, conventional explicit integration schemes fail to produce stable global solutions. Although fully implicit methods can overcome this difficulty, they are computationally expensive. The ImEx scheme developed by \citetalias{s25} combines the stability of implicit methods with the efficiency of explicit schemes, allowing the stiff conservation equations to be integrated both accurately and efficiently. Another important aspect of this work is the use of a variable adiabatic index equation of state. In trans-relativistic flows around compact objects, the temperature can vary by several orders of magnitude, causing the thermodynamic nature of the gas to change from non-relativistic to relativistic regimes. The use of an equation of state in which the adiabatic index varies self-consistently with temperature allows a smooth transition between the thermodynamic regimes and provides a more realistic description of the accretion and wind solutions.
Building upon this framework, we incorporated detailed radiative cooling processes and computed the observable spectra of both accretion and wind flows. We list the most important findings of this work below.

\begin{itemize}
    \item Our analysis reveals that accretion and wind solutions exhibit markedly different spectral characteristics. Accretion flows are predominantly X-ray bright, whereas wind solutions radiate primarily in the $\gamma$-ray regime owing to the dominance of Comptonized synchrotron emission. The wind solutions were found to be significantly more luminous and spectrally harder than their accretion counterparts for identical flow parameters.

    \item Despite the different spectral shapes of accretion and wind flows, both classes of solutions share a common property: the bulk of the observable emission originates from the innermost regions of the flow. We further demonstrated that the immediate vicinity of the compact object contributes less to the observed luminosity than expected from its local emissivity. In accretion flows, this reduction is caused primarily by photon capture in the strong gravitational field, while in wind solutions it results from the large optical depths near the launching region.

\item By decomposing the spectra into contributions from different radial zones, we showed that the high-energy emission is produced almost entirely in the inner flow, whereas the outer regions contribute mainly at lower frequencies.

\item We also investigated the effect of observer inclination and found that relativistic frequency shifts, Doppler boosting, and limb-darkening effects can substantially modify the observed spectra.

\item The role of shocks was examined for both the accretion and wind solutions. Accretion shocks produce dramatic enhancements in luminosity and significantly harden the spectra by increasing the post-shock temperature and density, thereby strengthening synchrotron emission and its Comptonization. In contrast, shocks in wind solutions have a comparatively modest impact on the overall luminosity and mainly enhance the low-frequency radio component. These distinct spectral responses provide potential observational diagnostics for identifying shocked and shock-free transonic flows.

\item Finally, we demonstrated that variations in angular momentum lead to qualitative changes in the topology of transonic solutions, including transitions between single-sonic-point and multiple-sonic-point regimes, as well as the formation of shocks. These topological changes are reflected in the emergent spectra, establishing a direct connection between the hydrodynamic structure of the flow and its radiative appearance.

\end{itemize}

The distinct spectral signatures predicted in this work provide a potential observational avenue for studying transonic accretion and thermally driven wind solutions around compact objects. In particular, the predominance of X-ray emission from accretion flows and the strong high-energy $\gamma$-ray component associated with wind solutions may serve as useful diagnostics of the underlying flow dynamics. Furthermore, the spectral modifications introduced by shocks offer an additional means of identifying multiple-sonic-point solutions and shock transitions in astrophysical systems. With the increasing sensitivity of current and upcoming multi-wavelength observatories, including high-energy X-ray and $\gamma$-ray missions, the theoretical predictions presented here may be tested against observations of accreting compact objects, thereby providing valuable constraints on the thermodynamic state, topology, and radiative properties of transonic flows. The present work therefore provides a unified framework linking the dynamics and spectral properties of both accretion and thermally driven wind solutions. To the best of our knowledge, this constitutes the first comprehensive study of the observable signatures of viscous transonic wind flows and highlights their potential importance for interpreting high-energy observations of compact astrophysical systems.

\begin{acknowledgements}
This work was supported by grant GA \v{C}R 25-15910S. The Astronomical Institute Ond\v{r}ejov is supported by project RVO:67985815 of the Academy of Sciences of the Czech Republic.

\end{acknowledgements}

\bibliographystyle{aa}
\bibliography{aa61653-26}

\begin{appendix}
\nolinenumbers
\section{Details on the equations and assumptions used}
\label{app:equations}
\begin{itemize}
    \item Assumption of one-temperature flow: In the current work, we assume that the temperature of all the species (electrons, protons and positrons) present inside the flow is the same, corresponding to a one-temperature flow. This assumption holds true if Coulomb coupling between the species is strong enough. Apart from this force, other types of energy exchange processes or collective effects like magneto-rotational instability (MRI) or plasma waves could lead to strong interactions between the species and hence a one-temperature flow \citep{p81,bc88,sharma07}.
Additionally, two-temperature flows suffer from degeneracy. For given constants of motion (CoM, hereafter), multiple solutions and hence spectra exist \citep{sc19a, scp20,sc22}. To avoid these complexities and assuming that collective effects dominate, this work deals only with one-temperature flows.
\item \citeauthor{pw80} potential: This potential successfully mimics the existence of the event horizon, the location of the marginally stable orbit, and the strong gravitational effects near the black hole. The form of the potential is given by
\begin{equation}
\label{eq:pw}
\Phi=-\frac{1}{2(r-1)}.
\end{equation}
    \item Equation of state: Matter is said to be relativistic when $\kb T>mc^2$ (where $\kb$ is the Boltzmann constant, $T$ is the temperature of the matter, $m$ is the mass of the species and $c$ is the speed of light). In this case, $\Gamma\sim 4/3$. When matter is non-relativistic, $\Gamma\sim 5/3$ and $\kb T<mc^2$. The CR EoS smoothly connects these two limits and naturally incorporates temperature dependence.
An important feature of this EoS is that relativistic behavior depends not only on temperature but also on particle mass, effectively on the ratio $T/m$. Since electrons are much lighter than protons, they become relativistic at significantly lower temperatures. The CR EoS explicitly includes particle masses and therefore also accounts for changes in flow composition, which are reflected through variations in $\Gamma$.
The expression for the energy density of matter, as given by \cite{cr09}, is:
\begin{equation}
e=\dfrac{\rho f}{\tk},
\label{eq:eos}
\end{equation}
where $f= (2-\xi) \left[ 1+\Theta \left( \dfrac{9 \Theta +3}{3 \Theta +2}\right)\right]+\xi \left[ \frac{1}{\chi}+\Theta \left( \dfrac{9 \Theta +3/\chi}{3 \Theta +2/\chi}\right)\right]$, $\tilde{K}=2-\xi(1-1/\chi)$, $\xi=\ndpro/\ndelec$ (composition parameter), $\chi=\melec/\mpro$, $\Theta=\kb T/(\melec c^2)$ (dimensionless temperature), and $\rho=\ndpro\mpro+\ndelec \melec+\ndpos\melec$ is the total mass density. Here, $T$ is the temperature in Kelvin, $\melec$ is the mass of an electron, $\mpro$ is the mass of a proton, and $\ndpro$, $\ndelec$ and $\ndpos$ are the number densities (in units of cm$^{-3}$) of protons, electrons and positrons, respectively. The composition parameter $\xi$ varies between 0 and 1, where 0 indicates a pure electron-positron flow while 1 corresponds to an electron-proton flow. Intermediate values describe mixed proton–electron–positron plasmas. Since the EoS depends on both temperature and particle masses, the adiabatic index $\Gamma$ is not fixed. Instead, it varies dynamically with the thermodynamic state and composition of the flow. The adiabatic index is defined as,
\begin{equation}
\label{eq:gamma}
    \Gamma=1+1/N, 
\end{equation}
where, $N=(1/2)~df/d\Theta$ is the polytropic index.
\item Half-height of the flow: The expression is given by \cite{kc14}:
\begin{equation}
    H=2(r-1)\sqrt{\Theta r/\tilde{K}}
    \label{eq:hh}
\end{equation}
\item Viscous prescription: The dynamical viscosity parameter is expressed as
\begin{equation}
\label{eq:dynvisc}
    \eta=2\rho H \nu_{\rm{visc}},
\end{equation}
where $\nu_{\rm{visc}}=\alpha \as^2/(\Gamma \Omega_{\rm K})$ is the kinematic viscosity parameter, $\Omega_{\rm K}^2=1/[2r(r-1)^2]$ is the square of Keplerian angular velocity and $\alpha$ is the \citeauthor{ss73} viscosity parameter.

\end{itemize}
\section{Transonic behavior of flows, nature of sonic points and shock transitions}
\label{app:sp}
\subsection{Sonic points}
\label{app:spsp}
The points where both the numerator and denominator in Eq. \ref{eq:dvdr} simultaneously vanish, i.e. where $\mathcal{N}=0$ and $\mathcal{D}=0$, correspond to the critical points (CPs) of the flow. At these locations, the velocity gradient takes an indeterminate $0/0$ form. In the present work, as well as in \citetalias{s25}, the terms critical point and sonic point are used interchangeably because the flow smoothly transitions from subsonic to supersonic states at these locations. The value of $d\vt/dr$ at the critical point is obtained by applying L’Hôpital’s rule, which reduces the problem to solving a quadratic equation in $d\vt/dr$ (see the appendix of \citetalias{s25}). Consequently, two roots are obtained. For accretion solutions, the physically relevant branch corresponds to the negative root because the magnitude of the radial inflow velocity increases as the radius decreases or, in other words, as matter approaches the compact object. On the other hand, the positive root represents wind or outflow solutions. In the simplest case of spherical accretion under pure gravitational influence, only a single sonic point exists, as originally demonstrated by \citet{b52}. However, when angular momentum, relativistic gravity, viscosity, and radiative processes are included, the flow topology becomes considerably more complex and may admit multiple sonic points (MSPs) \citep{lt80, f87, c96a, s25}. In relativistic rotating accretion flows, up to three sonic points may exist, namely the outer sonic point ($\rco$), middle sonic point ($\rcm$), and inner sonic point ($\rci$). The existence and nature of these multiple sonic points strongly depend on the chosen constants of motion (CoM), such as the specific energy, angular momentum, viscosity, and accretion rate. Among the three sonic points, $\rci$ and $\rco$ are generally of saddle or X-type nature, allowing physically acceptable transonic solutions to pass through them smoothly. In contrast, the middle sonic point ($\rcm$) is typically
of spiral or O-type nature, through which no global
physical solution can pass. The simultaneous presence of inner and outer X-type SPs is particularly important because it provides the necessary condition for the formation of standing or oscillating shocks in flows around compact objects.

\subsection{Shock transitions}
\label{app:spshock}
The expressions for the conservation of mass flux, energy flux, angular momentum flux, and radial momentum flux are, respectively: (i) $\mdot_+=\mdot_-$, (ii) $\dot{E}_+=\dot{E}_-$, (iii) $\dot{J}_+=\dot{J}_-$ (where $\dot{J}=\mdot\lambda+r^2\trp=\mdot \lambda_0$), and (iv) $W_++\Sigma_+\vt_+^2=W_-+\Sigma_-\vt_-^2$. Here, the indices $-$ and $+$ refer to the pre-shock and post-shock quantities, respectively.

Shock formation becomes possible only when the accretion flow possesses multiple sonic points. In such cases, the flow may undergo a discontinuous transition from one transonic branch to another while satisfying the Rankine--Hugoniot conditions \citep{c96a}. Physically, the shock connects a low-entropy supersonic branch to a higher-entropy subsonic branch, consistent with the second law of thermodynamics. For shocked accretion solutions, matter originating from a large distance first passes through $\rco$ and becomes supersonic. If the Rankine--Hugoniot conditions are fulfilled at some location $\rsh$, the flow undergoes a shock transition and abruptly becomes subsonic. As the matter continues to move inward, gravity accelerates the flow again and it passes through $\rci$, after which it becomes supersonic before finally crossing the event horizon in the case of black holes. In the case of wind solutions, the topology remains similar but the direction of motion is reversed. The outflow passes successively through the inner critical point, shock location, and outer critical point, i.e. $
\rci\rightarrow \rsh\rightarrow \rco$.
The existence of shocks substantially modifies the thermodynamic and radiative properties of the accretion flow. In particular, the post-shock region becomes hotter and denser due to compression, making it an efficient site for enhanced radiation and Comptonization \citep{cm95,kc14,scp20}.

\section{Double hump in wind spectra}
\label{app:winddh}

\begin{figure}[h!!!!!!!]
	\includegraphics[width=1.\columnwidth,  trim={0.cm 11.5cm 8.5cm 6.8cm},clip]{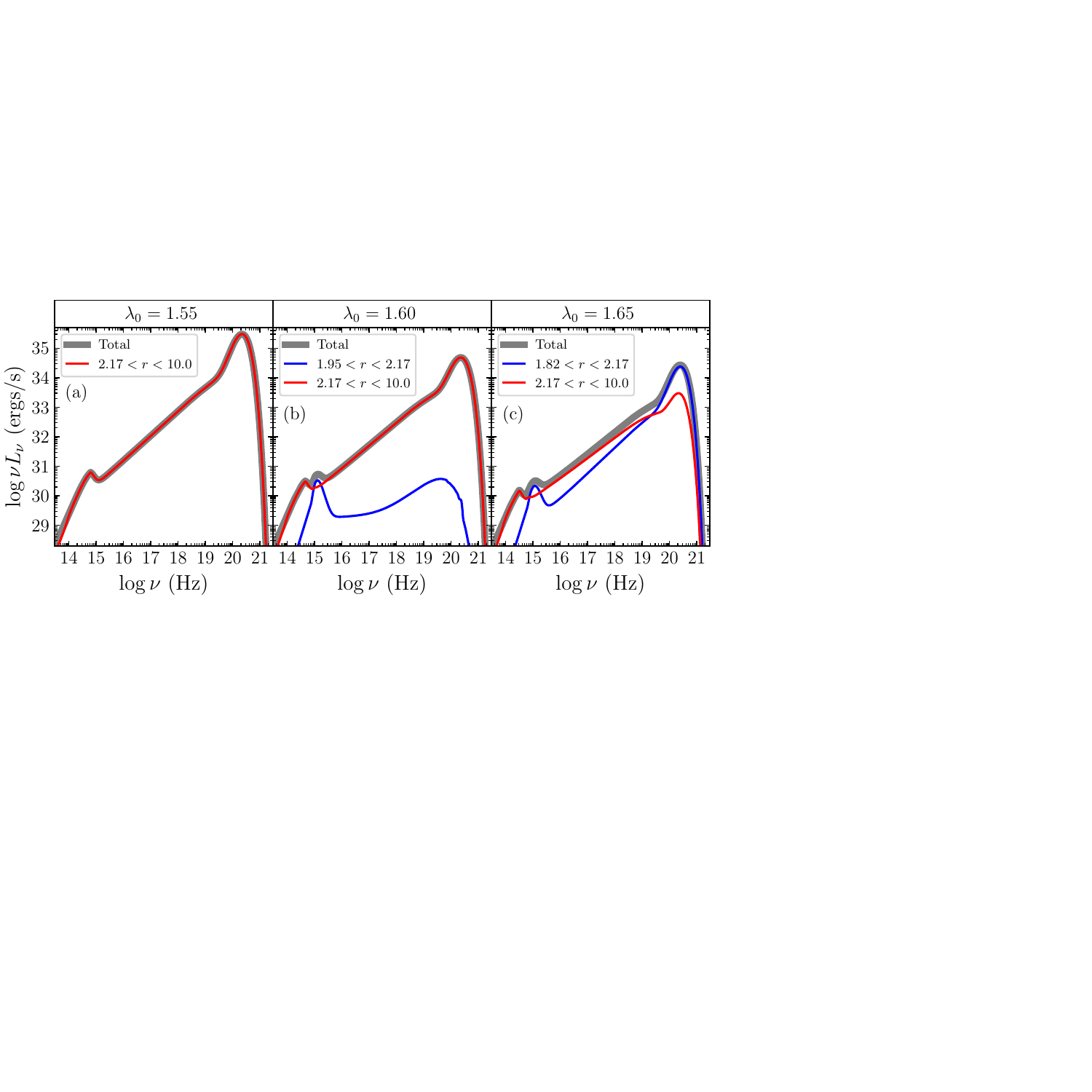}
    \caption{
    Radial origin of the double-humped feature in the wind spectra. From left to right, $\lambda_0$ increases and the second synchrotron hump becomes progressively visible. In all panels, the black curve denotes the total spectrum. The red curve shows the contribution from the region $2.17\rg<r<10\rg$, while the blue curve represents emission from $r<2.17\rg$. In panel (a), the inner region $r<2.17\rg$ does not contribute to the observed spectrum because of its high optical depth, and therefore only a single hump is present. The flow parameters are $E=1.0001$, $\alpha=0.01$, $\beta=0.1$, $\mdot=0.1\medd$, $\mbh=10\msolar$, and $\xi=1.0$.}\label{fig:doublehump}
\end{figure}

In this appendix, we investigate the origin of the double-humped feature observed in some wind spectra. The two humps arise from synchrotron emission and correspond to distinct turnover frequencies produced in different regions of the flow. To examine this feature, we consider solutions with $E=1.0001$, $\alpha=0.01$, $\beta=0.1$, $\mdot=0.1\medd$, $\mbh=10\msolar$, and $\xi=1.0$, while varying the angular momentum: (a) $\lambda_0=1.55$, (b) $\lambda_0=1.60$, and (c) $\lambda_0=1.65$. The total observable spectrum for each solution is shown by the thick black curve in Fig.~\ref{fig:doublehump}a--c. For $\lambda_0=1.55$ (panel a), only a single synchrotron hump is present. The spectrum originating from the region $2.17\rg<r<10\rg$ (red solid curve) is nearly indistinguishable from the total spectrum (black curve), indicating that almost all of the observable emission arises from this radial range. This suggests that the flow remains optically thick within $r<2.17\rg$, preventing a significant fraction of the radiation produced there from reaching a distant observer. Consequently, the observed synchrotron emission is dominated by radii larger than $2.17\rg$, and the single hump corresponds to the characteristic turnover frequency of this emitting region.

As the angular momentum is increased, radiation is able to escape from progressively smaller radii. The effective photosphere therefore moves inward, from $r=2.17\rg$ for $\lambda_0=1.55$ to $r=1.95\rg$ and $1.82\rg$ for $\lambda_0=1.60$ and $1.65$, respectively. This inward migration of the photosphere is a consequence of the reduced optical depth of the inner flow. In the present model, the optical depth depends on the local thermodynamic properties of the gas and its temperature \citep{turolla86,scp20}. Consequently, the hotter inner regions become progressively more transparent, allowing radiation from smaller radii to escape and contribute to the observed spectrum.
For $\lambda_0=1.60$ and $1.65$, radiation can escape from regions as close as $r=1.95\rg$ and $r=1.82\rg$, respectively. The blue curves in panels (b) and (c) show the spectral contribution from the newly visible regions, $1.95\rg<r<2.17\rg$ and $1.82\rg<r<2.17\rg$. These zones are located closer to the compact object and therefore possess higher temperatures and stronger magnetic fields than the outer emitting region. As a result, they generate synchrotron radiation with a higher characteristic turnover frequency. The double-humped structure therefore arises from the superposition of synchrotron emission originating in two physically distinct regions of the flow. The lower-frequency hump is produced by the outer region, $r>2.17\rg$, while the higher-frequency hump originates from the innermost region that becomes observable once the optical depth decreases sufficiently. The emergence of the second hump is thus directly linked to the inward migration of the effective photosphere, which exposes hotter and more strongly magnetized regions of the wind to a distant observer.
\end{appendix}

\end{document}